\documentclass[11pt,a4paper]{article}

\usepackage{jheppub}
\usepackage[utf8]{inputenc}
\usepackage[T1]{fontenc}
\usepackage{lmodern}
\usepackage{microtype}
\usepackage{booktabs}

\newcommand{\Tr}{\operatorname{Tr}}
\newcommand{\diag}{\operatorname{diag}}

\newcommand{\Imop}{\operatorname{Im}}
\newcommand{\dd}{\mathrm{d}}

\title{Standard Model fermion hierarchies and mixing from hybrid random matrix products}

\author{Joshua Schoetker}
\author{and Ke-Xun Sun}

\affiliation{Department of Electrical and Computer Engineering, University of Nevada, Las Vegas,\\Las Vegas, NV 89154, U.S.A.}

\emailAdd{schoetke@unlv.nevada.edu}
\emailAdd{ke-xun.sun@unlv.edu}

\abstract{Products of order-unity random matrices generate exponential fermion mass hierarchies without generation-dependent charges, yet homogeneous forward products of complex Ginibre matrices fail on average to reproduce the observed quark mass spacings and mixing angles. Because consecutive Euler digamma increments stand in a $2:1$ ratio, square forward products drive the expected logarithmic mass-spacing ratio toward $2$ and cause a shared left-handed quark bridge to invert Cabibbo-Kobayashi-Maskawa (CKM) mixing ($|V_{us}| \ll |V_{cb}|$). Here we show that both tensions are resolved on $\text{GL}(3, \mathbb{C})$ when left-handed weak doublets propagate through inverse-Ginibre steps and right-handed singlets through forward-Ginibre steps. Matrix inversion flips the doublet Iwasawa drift ratio from $2:1$ to $1:2$, generating Wolfenstein CKM ordering in $73\%$ of draws and combining with forward singlet cascades to yield a rational asymptotic spacing law spanning $[1/2, 2]$. We then derive closed-form single-step Vandermonde shifts, the double-coset Haar interface kernel, leading-order $F(2,2)$ CKM distributions, and a two-term CKM CP-phase formula, comparing the pure $\text{GL}(3, \mathbb{C})$ walk against a 4D vector-like messenger chain and its non-propagating auxiliary limit. Across $10^5$ one-loop renormalization-group-evolved draws with four external sector scales and zero continuous intra-sector parameters, integer step counts $(M_Q, M_L, M_u, M_d, M_e; M_{\nu,D}) = (6, 0, 8, 1, 9; 1)$ match all six charged-fermion mass spans to $0.039\text{ dex}$ (base-$10$ orders of magnitude) RMS median accuracy on a plateau shared with CKM-centered $M_Q = 5$ neighbors. We also quantify how linear multi-step variance growth lowers point predictive density relative to single-step Froggatt-Nielsen models.}


\begin{document}
\setlength{\emergencystretch}{1.5em}
\maketitle
\flushbottom

\section{Introduction}\label{sec:introduction}

The origin of the Standard Model (SM) fermion mass hierarchies and mixing angles remains one of the central open problems in particle physics~\cite{KobayashiMaskawa1973,PDG2024}. Evaluated from the $\overline{\text{MS}}$ running Yukawa couplings at the electroweak scale $\mu = M_Z$, the charged-fermion masses span five orders of magnitude in the up-quark sector ($m_t/m_u \approx 1.35 \times 10^5$, $\log_{10}(m_t/m_u) = 5.13$), three and a half orders of magnitude in the charged-lepton sector ($m_\tau/m_e \approx 3.47 \times 10^3$, $\log_{10}(m_\tau/m_e) = 3.54$), and three orders of magnitude in the down-quark sector ($m_b/m_d \approx 9.55 \times 10^2$, $\log_{10}(m_b/m_d) = 2.98$). Beyond these overall intra-sector spans, the three charged sectors and the neutrino sector display sharp structural contrasts:
\begin{enumerate}
\item \emph{Sector-dependent logarithmic spacing ratios:} The ratio of consecutive logarithmic mass gaps,
\begin{equation}
\mathcal{R}_{12/23}^{(f)} \equiv \frac{\ln(m_{f,2} / m_{f,1})}{\ln(m_{f,3} / m_{f,2})},
\label{eq:spacing_ratio_def}
\end{equation}
descends systematically from $\mathcal{R}_{12/23}^{(e)} = 1.89$ in the charged leptons to $\mathcal{R}_{12/23}^{(u)} = 1.10$ in the up quarks and $\mathcal{R}_{12/23}^{(d)} = 0.74 < 1$ in the down quarks.
\item \emph{Quark alignment vs.\ lepton anarchy:} The Cabibbo-Kobayashi-Maskawa (CKM) quark mixing matrix exhibits the hierarchical Wolfenstein ordering $|V_{us}| = 0.2250 \gg \allowbreak |V_{cb}| = 0.0418 \gg \allowbreak |V_{ub}| = 0.0037 \sim \allowbreak |V_{us}|\,|V_{cb}|$. By contrast, the Pontecorvo-Maki-Nakagawa-Sakata (PMNS) lepton mixing matrix features large solar and atmospheric mixing angles ($\sin\theta_{12}^{\text{PMNS}} = 0.554$ and $\sin\theta_{23}^{\text{PMNS}} = 0.738$) alongside $\sin\theta_{13}^{\text{PMNS}} = 0.148$ and a mild normal-ordered neutrino mass splitting $\log_{10}(\Delta m_{21}^2 /\allowbreak |\Delta m_{31}^2|) = \allowbreak -1.53$~\cite{PDG2024,Esteban2024}.
\end{enumerate}

In the Froggatt-Nielsen (FN) mechanism~\cite{FroggattNielsen1979} and its extra-dimensional, partial-compositeness, and deterministic flavor-clockwork counterparts~\cite{GrossmanNeubert2000,GherghettaPomarol2000,HuberShafi2001,PanicoWulzer2016,GiudiceMcCullough2017,Patel2017,Alonso2018}, flavor hierarchies are encoded by assigning generation-dependent horizontal charges $q_{L,i}, q_{R,j}$ (or generation-dependent clockwork gear counts and theory-space localization sites~\cite{CraigSutherland2018}) broken by a small parameter $\epsilon_{\text{FN}} \approx 0.225$, giving $(Y_f)_{ij} \sim \epsilon_{\text{FN}}^{q_{L,i} + q_{R,j}}$. An intriguing flavor-anarchic alternative without generation-dependent charges---introduced for neutrinos by Hall, Murayama, and Weiner~\cite{HallMurayamaWeiner2000} (with subsequent statistical and random-matrix analyses in refs.~\cite{deGouveaMurayama2003,BaiTorroba2012,deGouveaMurayama2015}), explored for matrix powers and radiative loops in refs.~\cite{HabaMurayama2001,RosenfeldRosner2001,Altmannshofer2014}, and formulated for charged-fermion matrix products by von~Gersdorff~\cite{vonGersdorff2017} (with subsequent random-clockwork extensions in refs.~\cite{deSouzaVonGersdorff2020,vonGersdorff2020})---is the \emph{stochastic hierarchy mechanism}. When effective Yukawa matrices arise from products of $M$ featureless $\mathcal{O}(1)$ random matrices $\hat{\mathbf{Y}}_f = \prod_{m=1}^M \mathbf{W}_m$ respecting exact $\text{U}(3)^5$ generational symmetry in the prior, exponential singular-value hierarchies emerge automatically from Oseledets' multiplicative ergodic theorem~\cite{Oseledets1968,Newman1986}.

Despite this conceptual economy, homogeneous forward-product ensembles $\hat{\mathbf{Y}}_f = \prod_{m=1}^M \mathbf{W}_m$ face two systematic phenomenological tensions when applied across all SM sectors. First, as observed numerically by von~Gersdorff for products of real uniform random matrices~\cite{vonGersdorff2017} (and shared by complex Ginibre products), forward products yield $m_2/m_1 > m_3/m_2$ ($\mathcal{R}_{12/23} > 1$) in roughly $77\text{--}81\%$ of draws for $M = 3\text{--}9$, matching the charged leptons ($\mathcal{R}_{12/23}^{(e)} = 1.89$) while placing the down-quark ordering $\mathcal{R}_{12/23}^{(d)} < 1$ in a $\sim 20\%$ minority tail. Second, when CKM alignment is generated by a shared left-handed forward quark product $\mathbf{B}_Q^{\text{fwd}} = \prod_{\ell=1}^{M_Q} \mathbf{W}_{Q,\ell}$, its singular-value hierarchy $b_1 \ll b_2 \ll b_3$ has median spacing $b_1/b_2 \ll b_2/b_3$. This inverts the typical CKM hierarchy ($|V_{us}| < |V_{cb}|$ in $71.4\%$ of draws at $M_Q = 6$, with median $|V_{us}|/|V_{cb}| \approx 0.27$ versus the observed $5.38$), while symmetric random-clockwork chains~\cite{deSouzaVonGersdorff2020,vonGersdorff2020} require continuous sector-dependent scaling parameters to deform their third-generation singular values against wavefunction saturation.

In this work, we trace both tensions in the complex Ginibre ensemble $\mathcal{G}_{\mathbb{C}}(3)$ to the exact Iwasawa ($QR$) digamma drift of $\text{GL}(3, \mathbb{C})$~\cite{Newman1986,Forrester2013,Akemann2013} and show that both are resolved simultaneously when weak doublets propagate through inverse-Ginibre steps ($\mathbf{W}^{-1}$) while weak singlets propagate through forward-Ginibre steps ($\mathbf{W}^{+1}$)~\cite{Forrester2014,IpsenKieburg2014,KuijlaarsZhang2014,KuijlaarsStivigny2014}:
\begin{itemize}
\item \emph{Three-way drift classification on $\text{GL}(3, \mathbb{C})$ (section~\ref{sec:homogeneous_obstruction}):} For $\mathbf{W}_m \sim \mathcal{G}_{\mathbb{C}}(3)$, the reverse-column $QR$ radial entries satisfy $3r_{m,k}^2 \sim \operatorname{Gamma}(k, 1)$ ($k = 1, 2, 3$) with logarithmic drift $\mathbb{E}[\ln r_{m,k}] = \frac{1}{2}[\psi(k) - \ln 3]$. Because $[\psi(2) - \psi(1)]/[\psi(3) - \psi(2)] = 1/(1/2) = 2$, square forward products have asymptotic drift ratio $\mathcal{R}_{12/23}^{\text{asym}}(\text{fwd}) = 2.00$ and inverted median CKM scaling, a property that persists for rectangular intermediates ($\mathcal{R}_{12/23}^{\text{asym}} = (2+\nu_m)/(1+\nu_m) > 1$) and under 4D kinetic dressing. Conversely, pure inverse products reverse singular-value ordering ($\sigma_k(\mathbf{W}^{-1}) = \sigma_{4-k}(\mathbf{W})^{-1}$) to give $\mathcal{R}_{12/23}^{\text{asym}}(\text{inv}) = 0.50$, while mixed bi-random steps $\mathbf{W}_1^{-1}\mathbf{W}_2$ yield equal $\frac{3}{4}\text{ nat}$ (natural-logarithmic) gaps with $\mathcal{R}_{12/23}^{\text{asym}}(\text{mix}) = 1.00$ and $|V_{us}| \sim |V_{cb}|$.
\item \emph{Chiral inverse-forward mechanism, directed 4D quiver benchmark, and auxiliary limit (section~\ref{sec:hybrid_messenger}):} Pairing a left-handed inverse bridge $\mathbf{B}_L = \prod_{\ell=1}^{M_L} \mathbf{W}_{L,\ell}^{-1}$ on weak doublets with a right-handed forward cascade $\mathbf{C}_R = \prod_{m=1}^{M_R} \mathbf{W}_{R,m}$ on weak singlets yields Wolfenstein CKM ordering $|V_{us}| > |V_{cb}| > |V_{ub}|$ in $73.2\%$ of draws at $M_Q = 6$ and produces the rational asymptotic spacing law $\mathcal{R}_{12/23}^{\text{asym}}(M_L, M_R) = (M_L + 2M_R)/(2M_L + M_R) \in [0.5, 2.0]$. While the four overall inter-sector scales remain external boundary inputs, all intra-sector hierarchies arise without horizontal generational charges. We benchmark an anomaly-free 4D vector-like messenger quiver whose monotonically oriented $\prod \text{U}(3)_{\text{site}}$ pathway forbids mixed bi-random steps without extra spurions, contrasting the kinetic-saturation and gauge-running tensions of propagating 4D messengers against a zero-derivative Grassmann auxiliary limit with $\mathbf{Z}_{L,R} = \mathbf{1}_3$ and $\Delta b_i = 0$.
\item \emph{Finite-$M$ random-matrix theory and $10^5$-draw RGE benchmark (sections~\ref{sec:analytical_theory} and~\ref{sec:monte_carlo_audit}):} We derive exact $M=1$ Wishart and Takagi Vandermonde shifts, the $\text{U}(3)/(\text{U}(2)\times \text{U}(1))$ double-coset Haar interface kernel $\mathcal{J}(s)$, leading-order Schur-complement $F(2,2)$ CKM distributions~\cite{vonGersdorff2019}, and a two-term CKM CP-phase approximation. Evolving $N = 10^5$ realizations under the one-loop SM renormalization-group equations (RGEs, including the downward electroweak running of $|V_{cb}|$ and $|V_{ub}|$), we perform a 120-point integer scan over $(M_Q, M_u, M_d)$ using block-factorized $k$-nearest-neighbor ($k$-NN) predictive densities. We show that $(6, 0, 8, 1, 9; 1)$ achieves $\text{RMS}_6^{\text{mass}} = 0.039\text{ dex}$ across all six charged-fermion mass spans on a narrow predictive-density plateau shared with CKM-centered $M_Q = 5$ neighbors such as $(5, 0, 9, 2, 9; 1)$, $(5, 0, 8, 2, 9; 1)$, and $(5, 0, 8, 1, 9; 1)$ that center $|V_{us}| \approx 0.20\text{--}0.22$ and $|V_{cb}| \approx 0.041\text{--}0.045$ directly on experiment, and we quantify the $\operatorname{Var}[\ln\sigma_k] \propto M$ dispersion trade-off against Froggatt-Nielsen benchmarks.
\end{itemize}

\section{Drift classification on \texorpdfstring{$\text{GL}(3, \mathbb{C})$}{GL(3, C)} and the hybrid messenger model}\label{sec:messenger_lagrangian}

\subsection{Three-way Iwasawa drift classification for Ginibre products}\label{sec:homogeneous_obstruction}

Let $\mathcal{G}_{\mathbb{C}}(N_{\text{gen}})$ denote the $N_{\text{gen}} \times N_{\text{gen}}$ complex Ginibre ensemble with Gaussian probability density
\begin{equation}
P(\mathbf{W}) = \left(\frac{N_{\text{gen}}}{\pi}\right)^{N_{\text{gen}}^2} \exp\!\left[-N_{\text{gen}} \Tr\!\left(\mathbf{W}^\dagger \mathbf{W}\right)\right],
\label{eq:ginibre_density}
\end{equation}
whose entries $W_{ij}$ are independent complex Gaussians of mean zero and variance $1/N_{\text{gen}}$ ($\mathbb{E}[\Tr(\mathbf{W}^\dagger\mathbf{W})] = N_{\text{gen}}$). Physically, conserved $\text{U}(1)$ fermion-number (or hypercharge) phase equivariance restricts linearized inter-generational transfer operators to $\mathbb{C}$-linear matrices in $\text{GL}(N_{\text{gen}}, \mathbb{C})$ (preserving Dirac mass degeneracy, unlike unrestricted real transformations in $\text{GL}(2N_{\text{gen}}, \mathbb{R})$), and Jaynes' maximum-entropy principle subject only to an isotropic $\text{U}(N_{\text{gen}})_L \times \text{U}(N_{\text{gen}})_R$-invariant Frobenius variance constraint $\mathbb{E}[\frac{1}{N_{\text{gen}}}\Tr(\mathbf{W}^\dagger\mathbf{W})] = 1$ uniquely selects the complex Ginibre measure~\eqref{eq:ginibre_density}. Linear level repulsion $p(\sigma_1) \propto \sigma_1$ as $\sigma_1 \to 0^+$ ensures that $\mathbf{W} \sim \mathcal{G}_{\mathbb{C}}(N_{\text{gen}})$ is invertible almost surely with finite logarithmic moments $\mathbb{E}[|\ln\sigma_k(\mathbf{W})|^p] < \infty$ for all $p \ge 1$. Conversely, the largest singular value $\tilde{\sigma}_{N_{\text{gen}}} = [\sigma_1(\mathbf{W})]^{-1}$ of the unregularized inverse $\mathbf{W}^{-1}$ carries a Pareto upper tail $p(\tilde{\sigma}_{N_{\text{gen}}}) \propto \tilde{\sigma}_{N_{\text{gen}}}^{-3}$ whose quadratic moment $\mathbb{E}[\tilde{\sigma}_{N_{\text{gen}}}^2]$ diverges logarithmically prior to projective normalization or 4D wavefunction regularization.

For $N_{\text{gen}} = 3$, denoting by $\mu_k(M_{\text{inv}}, M_{\text{fwd}})$ the cumulative $k$-th Iwasawa logarithmic drift (in nats) across $M_{\text{inv}}$ inverse and $M_{\text{fwd}}$ forward steps, reverse-column Gram-Schmidt $QR$ factorization of a forward product $\prod_{m=1}^M \mathbf{W}_m$ yields independent radial increments $3r_{m,k}^2 \sim \operatorname{Gamma}(k, 1)$ ($k = 1, 2, 3$)~\cite{Newman1986,Forrester2013,Akemann2013} with per-step drift $\mu_k(0,1) = \frac{1}{2}[\psi(k) - \ln 3]$, where $\psi(k) = \Gamma'(k)/\Gamma(k)$ satisfies $\psi(2) - \psi(1) = 1$ and $\psi(3) - \psi(2) = 1/2$. Elementary transfer matrices on $\text{GL}(3, \mathbb{C})$ therefore separate into three universality classes according to how disorder enters each step:
\begin{enumerate}
\item[(a)] \emph{Forward steps ($\mathbf{W}_m$, $2:1$ drift):} Because $[\psi(2) - \psi(1)]/[\psi(3) - \psi(2)] = 2$, any square homogeneous forward product $\hat{\mathbf{Y}}_f = \prod_{m=1}^M \mathbf{W}_m$ locks the ratio of consecutive Iwasawa drifts to $2:1$, driving the asymptotic spacing ratio to
\begin{equation}
\begin{aligned}
\frac{\mu_2(0, M) - \mu_1(0, M)}{\mu_3(0, M) - \mu_2(0, M)} &= \frac{\psi(2) - \psi(1)}{\psi(3) - \psi(2)} = 2.00, \\
\mathcal{R}_{12/23}^{\text{asym}}(\text{fwd}) &\equiv \lim_{M \to \infty} \frac{\mathbb{E}[\ln(\sigma_2/\sigma_1)]}{\mathbb{E}[\ln(\sigma_3/\sigma_2)]} = 2.00.
\end{aligned}
\label{eq:fwd_nogo_ratio}
\end{equation}
At finite $M \in [3, 9]$, $\mathbb{P}(\mathcal{R}_{12/23} < 1)$ is restricted to $19\text{--}23\%$ of realizations. If intermediate matrices are rectangular $N_m \times N_{m-1}$ Ginibre factors with excess dimension $\nu_m \equiv N_m - 3 \ge 0$~\cite{Akemann2013}, the Gamma shape parameters shift to $k + \nu_m$ and $\mathcal{R}_{12/23}^{\text{asym}} = (2 + \nu_m)/(1 + \nu_m) \in (1, 2]$ remains strictly above unity. Moreover, on a shared left-handed forward quark bridge $\mathbf{B}_Q^{\text{fwd}} = \prod_{\ell=1}^{M_Q} \mathbf{W}_{Q,\ell}$ with singular values $b_1 \ll b_2 \ll b_3$, the $2:1$ drift gives $\mathbb{E}[\ln(b_1/b_2)] = -\frac{1}{2}M_Q + \mathcal{O}(1) < \mathbb{E}[\ln(b_2/b_3)] = -\frac{1}{4}M_Q + \mathcal{O}(1)$. At $(M_Q, M_u, M_d) = (6, 8, 1)$, this yields $|V_{us}| > |V_{cb}|$ in only $28.6\%$ of draws ($27.0\%$ for full Wolfenstein ordering), suppresses $\operatorname{Med}[|V_{us}|/|V_{cb}|] \approx 0.27$ by a factor of $20$ below the empirical ratio $5.38$, and lowers the 10-observable predictive density by $\Delta\ln\hat{p}_{10} = -1.53\text{ nats}$ ($\approx 4.6\times$, with a $2.5\times$ drop in $\pm 0.50\text{ dex}$ box hit rate) relative to an inverse bridge. This qualitative bias is universal across standard entry priors: replacing complex Ginibre matrices with $3 \times 3$ real Ginibre steps ($\frac{3}{2}r_k^2 \sim \operatorname{Gamma}(k/2, 1)$) shifts $\mathcal{R}_{12/23}^{\text{asym}}(\text{fwd})$ to $[\psi(1)-\psi(1/2)]/[\psi(3/2)-\psi(1)] = \ln 2/(1 - \ln 2) \approx 2.26$ (and the hybrid range to $[0.44, 2.26]$) while eliminating tree-level CP violation ($\delta_{\text{CKM}} = 0$), and i.i.d.\ uniform complex or real entries~\cite{vonGersdorff2017} match the Gaussian ordering fractions within $< 1\%$ at $M = 6$.
\item[(b)] \emph{Persistence under 4D kinetic dressing ($\mathbf{Z}_{L,R} \neq \mathbf{1}_3$):} In a 4D forward messenger chain with hopping parameters $\kappa_j > 0$~\cite{vonGersdorff2017,deSouzaVonGersdorff2020}, integrating out heavy stages dresses $\mathbf{A}_{M_Q} \equiv \prod_{j=1}^{M_Q}(\kappa_j\mathbf{W}_{Q,j})$ (singular values $x_1 < x_2 < x_3$) into $\mathbf{P}_Q^{\text{fwd}} = \mathbf{Z}_L^{-1/2}\mathbf{A}_{M_Q}$, where $\mathbf{Z}_L = \mathbf{1}_3 + \sum_{\ell=1}^{M_Q} \mathbf{A}_\ell\mathbf{A}_\ell^\dagger \succeq \mathbf{1}_3 + \mathbf{A}_{M_Q}\mathbf{A}_{M_Q}^\dagger$. By Loewner monotonicity and Weyl's inequality, $\hat{b}_k \equiv \sigma_k(\mathbf{P}_Q^{\text{fwd}})$ satisfies $\|\mathbf{Z}_L\|_{\text{op}}^{-1/2} x_k \le \hat{b}_k \le f(x_k) \equiv x_k/\sqrt{1+x_k^2} < 1$, with equality $\hat{b}_k = f(x_k)$ for terminal dressing $\mathbf{Z}_L = \mathbf{1}_3 + \mathbf{A}_{M_Q}\mathbf{A}_{M_Q}^\dagger$. The exact algebraic identity
\begin{equation}
\frac{f(x_2)/f(x_3)}{f(x_1)/f(x_2)} = \left(\frac{x_2/x_3}{x_1/x_2}\right) \frac{\sqrt{(1+x_1^2)(1+x_3^2)}}{1+x_2^2}
\label{eq:exact_saturation_identity}
\end{equation}
shows that whenever $|V_{cb}| \sim \hat{b}_2/\hat{b}_3 \approx 0.042 \ll 1$ ($x_1 \ll x_2 \ll 1$), third-generation saturation ($x_3 \gtrsim 1$) increases $(\hat{b}_2/\hat{b}_3)/(\hat{b}_1/\hat{b}_2)$ and further suppresses $|V_{us}|/|V_{cb}|$, while right-handed terminal dressing compresses $m_3/m_2$ and drives $\mathcal{R}_{12/23}$ even further above $2.00$.
\item[(c)] \emph{Inverse steps ($\mathbf{W}_\ell^{-1}$, $1:2$ drift) vs.\ mixed bi-random steps ($\mathbf{W}_{1,\ell}^{-1}\mathbf{W}_{2,\ell}$, $1:1$ drift):} Matrix inversion reverses singular-value ordering ($\tilde{\sigma}_k = \sigma_{4-k}^{-1}$), flipping the Iwasawa drift of a pure inverse product $\prod_{\ell=1}^M \mathbf{W}_\ell^{-1}$ to $\mu_k(M, 0) = -\frac{M}{2}[\psi(4-k) - \ln 3]$ with $\mathcal{R}_{12/23}^{\text{asym}}(\text{inv}) = 0.50$, which aligns CKM mixing ($|V_{us}| \gg |V_{cb}|$) but under-predicts the up-quark ($1.10$) and charged-lepton ($1.89$) spacing ratios on its own. Conversely, if each stage combines independent inverse and forward factors $\mathbf{Q}_\ell = \mathbf{W}_{1,\ell}^{-1}\mathbf{W}_{2,\ell}$ (as occurs in symmetric random clockworks when both on-site masses and nearest-neighbor links are disordered~\cite{deSouzaVonGersdorff2020}), the per-step drift $\frac{1}{2}[\psi(k) - \psi(4-k)] = (-\frac{3}{4}, 0, +\frac{3}{4})\text{ nats}$ has equal $\frac{3}{4}\text{ nat}$ gaps, locking $\mathcal{R}_{12/23}^{\text{asym}}(\text{mix}) = 1.00$ and yielding unhierarchical $|V_{us}| \sim |V_{cb}|$.
\end{enumerate}

\subsection{The hybrid inverse-forward ensemble and 4D messenger benchmark}\label{sec:hybrid_messenger}

\subsubsection{Pure \texorpdfstring{$\text{GL}(3, \mathbb{C})$}{GL(3, C)} boundary ensemble and external scale prescriptions}\label{sec:pure_gl3_walk}

Section~\ref{sec:homogeneous_obstruction} motivates combining opposite step orientations on $\text{GL}(3, \mathbb{C})$: inverse steps ($\mathbf{W}^{-1}$) carry a $1:2$ drift that aligns CKM mixing ($|V_{us}| \gg |V_{cb}|$), while forward steps ($\mathbf{W}^{+1}$) carry a $2:1$ drift matching the charged-lepton spectrum. We first define the pure hybrid inverse-forward boundary ensemble at the ultraviolet (UV) matching scale $\Lambda_{\text{UV}}$ and specify its external scale prescriptions, before examining a 4D vector-like messenger benchmark and its non-propagating auxiliary limit in section~\ref{sec:4d_messenger_completion}.

Let $\mathbf{W}_{\alpha,\ell} \sim \mathcal{G}_{\mathbb{C}}(3)$ be i.i.d.\ complex Ginibre matrices with density~\eqref{eq:ginibre_density}. Specializing generic hybrid step counts $(M_L, M_R)$ to $(M_Q, M_u)$ for up quarks, $(M_Q, M_d)$ for down quarks, and $(M_L, M_e)$ for charged leptons, the dimensionless boundary products $\hat{\mathbf{Y}}_u, \hat{\mathbf{Y}}_d, \hat{\mathbf{Y}}_e \in \text{GL}(3, \mathbb{C})$ at $\mu = \Lambda_{\text{UV}}$ read:
\begin{align}
\hat{\mathbf{Y}}_u &= \mathbf{B}_Q \mathbf{C}_u = \left(\prod_{\ell=1}^{M_Q} \mathbf{W}_{Q,\ell}^{-1}\right) \left(\prod_{m=1}^{M_u} \mathbf{W}_{u,m}\right), \label{eq:Yu_product} \\
\hat{\mathbf{Y}}_d &= \mathbf{B}_Q \mathbf{C}_d = \left(\prod_{\ell=1}^{M_Q} \mathbf{W}_{Q,\ell}^{-1}\right) \left(\prod_{m=1}^{M_d} \mathbf{W}_{d,m}\right), \label{eq:Yd_product} \\
\hat{\mathbf{Y}}_e &= \mathbf{B}_L \mathbf{C}_e = \left(\prod_{\ell=1}^{M_L} \mathbf{W}_{L,\ell}^{-1}\right) \left(\prod_{m=1}^{M_e} \mathbf{W}_{e,m}\right) \qquad (\mathbf{B}_L = \mathbf{1}_3 \text{ for } M_L = 0), \label{eq:Ye_product}
\end{align}
where $\text{SU}(2)_L$ gauge invariance requires $\hat{\mathbf{Y}}_u$ and $\hat{\mathbf{Y}}_d$ to share the identical left-handed quark bridge $\mathbf{B}_Q$. Because each forward step carries third-generation drift $\mu_3(0,1)/\ln 10 \approx -0.038\text{ dex}$ ($\log_{10}$ units) whereas each inverse step carries $\mu_3(1,0)/\ln 10 \approx +0.364\text{ dex}$ (plus the finite-$M$ Vandermonde shift $\Delta_{L,3}^{\text{SVD}}(6)/\ln 10 = -\Delta_{R,1}^{\text{SVD}}(6)/\ln 10 \approx +0.32\text{ dex}$ derived in section~\ref{sec:iwasawa_theory}), the unnormalized medians at $(M_Q, M_L, M_u, M_d, M_e) = (6, 0, 8, 1, 9)$ satisfy $\operatorname{Med}[\sigma_3(\hat{\mathbf{Y}}_d)] \approx 260 > \operatorname{Med}[\sigma_3(\hat{\mathbf{Y}}_u)] \approx 146 \gg \operatorname{Med}[\sigma_3(\hat{\mathbf{Y}}_e)] \approx 0.94$. Rescaling every random factor by a universal constant $\mathbf{W} \to \kappa\mathbf{W}$ multiplies $\hat{\mathbf{Y}}_f$ by $\kappa^{M_R - M_L}$ with net exponents $\Delta M_d = 1 - 6 = -5 < \Delta M_u = 8 - 6 = +2 < \Delta M_e = 9 - 0 = +9$. Because $\kappa^{\Delta M_d - \Delta M_u} = \kappa^{-7}$ whereas $\kappa^{\Delta M_e - \Delta M_u} = \kappa^{+7}$, any universal step scale $\kappa$ cancels identically in $[\sigma_3(\hat{\mathbf{Y}}_d)/\sigma_3(\hat{\mathbf{Y}}_u)][\sigma_3(\hat{\mathbf{Y}}_e)/\sigma_3(\hat{\mathbf{Y}}_u)] \propto \kappa^{-7}\cdot\kappa^{+7} = \kappa^0$, leaving an unnormalized median product $\approx 1.1 \times 10^{-2}$ versus the empirical UV value $\approx 4.3 \times 10^{-4}$. Consequently, the hybrid walk governs \emph{intra-sector} hierarchies only (with zero continuous intra-sector parameters and zero generational charges), while the overall inter-sector scales $y_t$, $y_b/y_t \sim 0.02$, and $y_\tau/y_t \sim 0.01$ require external sector prefactors ($c_u \approx 3.3 \times 10^{-3}$, $c_d \approx 3.9 \times 10^{-5}$ with $c_d/c_u \approx 1.2 \times 10^{-2}$, and $c_e \approx 1.1 \times 10^{-2}$, e.g.\ from two-Higgs-doublet $\tan\beta$ or sector-specific Higgs portals) supplied as boundary inputs. Likewise, $M_Q \ne M_u \ne M_d \ne M_e$ is intrinsically chiral and incompatible with minimal $\text{SU}(5)$ or Pati-Salam multiplet unification.

For light Majorana neutrinos, the dimension-5 Weinberg operator~\cite{Weinberg1979},
\begin{equation}
\mathcal{L}_{d=5} = -\frac{c_\nu^2}{2 M_{\text{Maj}}} \left(\boldsymbol{\kappa}_\nu\right)_{ij} \left(\overline{L}_{Li}\, \tilde{H}\right)\left(\tilde{H}^\top L_{Lj}^c\right) + \text{h.c.}, \qquad
\mathbf{M}_\nu(\Lambda_{\text{UV}}) = \frac{c_\nu^2 v^2}{2 M_{\text{Maj}}} \boldsymbol{\kappa}_\nu,
\label{eq:weinberg_operator}
\end{equation}
arises via the Type-I seesaw mechanism ($\tilde{H} \equiv i\sigma_2 H^*$) from three heavy right-handed Majorana neutrinos $\nu_{R,i} \sim (\mathbf{1}, \mathbf{1})_0$ with symmetric mass matrix $M_{\text{Maj}} \boldsymbol{\mathcal{M}}_N \equiv \frac{M_{\text{Maj}}}{\sqrt{2}}(\mathbf{G}_N + \mathbf{G}_N^\top)$ ($\mathbf{G}_N \sim \mathcal{G}_{\mathbb{C}}(3)$) coupled through $M_{\nu,D} = 1$ Dirac Yukawa factor $\mathbf{W}_\nu \sim \mathcal{G}_{\mathbb{C}}(3)$, giving $\boldsymbol{\kappa}_\nu^{\text{inv}} = \mathbf{W}_\nu \boldsymbol{\mathcal{M}}_N^{-1} \mathbf{W}_\nu^\top$. In a minimal single-Higgs 4D effective theory, a single Higgs wavefunction factor $Z_H$ rescales all three Dirac sectors universally and cannot normalize $\mathbf{Y}_u, \mathbf{Y}_d, \mathbf{Y}_e$ independently by $\|\hat{\mathbf{Y}}_f\|_F$ without introducing either multi-Higgs portals or decoupled scalar singlet fields that relax to fix each sector's Frobenius norm in the UV without cross-coupling $\mathbf{Y}_u$ and $\mathbf{Y}_d$ through $\mathbf{B}_Q$. To evolve from $\Lambda_{\text{UV}}$ to $M_Z$ under the one-loop SM RGEs (appendix~\ref{app:rg_invariance}), we therefore evaluate two complementary prescriptions for the four external sector scales:
\begin{itemize}
\item \emph{Prescription I (projective normalization on $\text{PGL}(3, \mathbb{C})$):} Fixes each sector's Frobenius norm at $\Lambda_{\text{UV}}$ to the empirical SM boundary value $y_{f,0} \equiv \sqrt{\Tr(\mathbf{Y}_f^{\text{SM}}(\Lambda_{\text{UV}})^\dagger \mathbf{Y}_f^{\text{SM}}(\Lambda_{\text{UV}}))}$ ($y_{u,0} \approx 0.485$, $y_{d,0} \approx 0.010$, $y_{e,0} \approx 0.010$, corresponding to $y_t(M_Z) = 0.993$) and anchors the atmospheric splitting to $\sqrt{|\Delta m_{31}^2|} = 50.1\text{ meV}$:
\begin{equation}
\mathbf{Y}_f^{\text{(I)}}(\Lambda_{\text{UV}}) = y_{f,0} \frac{\hat{\mathbf{Y}}_f}{\left\|\hat{\mathbf{Y}}_f\right\|_F}, \qquad
m_{\nu k}^{\text{(I)}} = \sqrt{\left|\Delta m_{31}^2\right|}\,\frac{\sigma_k(\boldsymbol{\kappa}_\nu^{\text{inv}})}{\sqrt{\sigma_3(\boldsymbol{\kappa}_\nu^{\text{inv}})^2 - \sigma_1(\boldsymbol{\kappa}_\nu^{\text{inv}})^2}}.
\label{eq:Y_phys_norm}
\end{equation}
Note that projective division by $\|\hat{\mathbf{Y}}_f\|_F$ is distinct from conditioning $\text{GL}(3, \mathbb{C})$ on fixed $m_{f,3}$ because $\sigma_3(\hat{\mathbf{Y}}_f)$ correlates with intra-sector ratios and CKM angles across the shared bridge $\mathbf{B}_Q$.
\item \emph{Prescription II (minimal single-Higgs fixed prefactors on $\text{GL}(3, \mathbb{C})$):} Multiplies $\hat{\mathbf{Y}}_f$ by fixed deterministic constants $c_f \equiv y_{f,0} / \operatorname{Med}[\sigma_3(\hat{\mathbf{Y}}_f)] > 0$:
\begin{equation}
\mathbf{Y}_f^{\text{(II)}}(\Lambda_{\text{UV}}) = c_f \hat{\mathbf{Y}}_f, \qquad
m_{\nu k}^{\text{(II)}} = \sqrt{\left|\Delta m_{31}^2\right|}\,\frac{\sigma_k(\boldsymbol{\kappa}_\nu^{\text{inv}})}{\operatorname{Med}\!\left[\sigma_3(\boldsymbol{\kappa}_\nu^{\text{inv}})\right]},
\label{eq:Y_phys_affine}
\end{equation}
conditioning on draws within a factor-of-2 top-Yukawa window $y_t^{\text{draw}}(\Lambda_{\text{UV}}) \in [0.242, 0.969]$ ($31.9\%$ acceptance efficiency for $y_t$ alone, or $7.6\%$ across all four third-generation scales simultaneously).
\end{itemize}

\subsubsection{4D vector-like messenger benchmark, directed quiver orientation, and UV limits}\label{sec:4d_messenger_completion}

To examine how opposite transfer orientations arise in 4D effective field theory---and to stress-test the ultraviolet consequences of realizing intermediate matrix steps via propagating 4D fields---augment the boundary SM fermion kinetic terms $\overline{\psi}_L i\gamma^\mu D_\mu \psi_L + \overline{f}_R i\gamma^\mu D_\mu f_R$ with $M_L$ stages of heavy vector-like $\text{SU}(2)_L$-doublet Dirac messengers $\Psi_\ell = \Psi_{\ell,L} + \Psi_{\ell,R}$ ($1 \le \ell \le M_L$, chiral boundary mode $\Psi_{M_L+1,L} \equiv \psi_L \in \{Q_L, L_L\}$) and $M_R$ stages of vector-like singlet Dirac messengers $\mathcal{X}_m^{(f)} = \mathcal{X}_{m,L}^{(f)} + \mathcal{X}_{m,R}^{(f)}$ ($1 \le m \le M_R$, chiral boundary mode $\mathcal{X}_{M_R+1,R}^{(f)} \equiv f_R \in \{u_R, d_R, e_R\}$) coupled to the SM Higgs $H_f$ (with $H_u \equiv \tilde{H} = i\sigma_2 H^*$ and $H_{d,e} \equiv H$ in the single-Higgs SM) at $(\ell, m) = (1, 1)$~\cite{HillPokorskiWang2001,GiudiceMcCullough2017,vonGersdorff2017,deSouzaVonGersdorff2020}:
\begin{equation}
\begin{aligned}
\mathcal{L}_{\text{chain}} &= \sum_{\ell=1}^{M_L} \overline{\Psi}_\ell \, i\gamma^\mu D_\mu \Psi_\ell - \sum_{\ell=1}^{M_L} \left(\overline{\Psi}_{\ell,R}\,\mathbf{M}_{L,\ell}\,\Psi_{\ell,L} - \overline{\Psi}_{\ell,R}\,\mathbf{K}_{L,\ell}\,\Psi_{\ell+1,L} + \text{h.c.}\right) \\
&\quad + \sum_{m=1}^{M_R} \overline{\mathcal{X}}_m^{(f)} \, i\gamma^\mu D_\mu \mathcal{X}_m^{(f)} - \sum_{m=1}^{M_R} \left(\overline{\mathcal{X}}_{m,L}^{(f)}\,\mathbf{M}_{R,m}^{(f)}\,\mathcal{X}_{m,R}^{(f)} - \overline{\mathcal{X}}_{m,L}^{(f)}\,\mathbf{K}_{R,m}^{(f)}\,\mathcal{X}_{m+1,R}^{(f)} + \text{h.c.}\right) \\
&\quad - \left(\overline{\Psi}_{1,L} H_f Y_{0,f} \mathcal{X}_{1,R}^{(f)} + \text{h.c.}\right).
\end{aligned}
\label{eq:messenger_lagrangian}
\end{equation}
For a generic sector with $(M_L, M_R)$ doublet and singlet stages, impose the product flavor symmetry $\text{U}(3)_0 \times \allowbreak \prod_{a=2}^{M_L+1} \text{U}(3)_{L,a} \times \allowbreak \prod_{f\in\{u,d,e\}}\prod_{b=2}^{M_R+1} \text{U}(3)_{R,f,b}$ (identifying the Higgs-boundary site groups $\text{U}(3)_{L,1} = \text{U}(3)_{R,f,1} \equiv \text{U}(3)_0$ so that $Y_{0,f}\mathbf{1}_3$ is an exact $\text{U}(3)_0$ singlet, with independent $b \ge 2$ site groups for $u_R$, $d_R$, and $e_R$ while hypercharge forbids cross-sector right-handed bilinears) with the single-group field assignments:
\begin{equation}
\begin{aligned}
\text{Doublets:} &\quad \Psi_{a,L} \sim \mathbf{3}_{L,a} \; (1 \le a \le M_L+1), \quad \Psi_{\ell,R} \sim \mathbf{3}_{L,\ell+1} \; (1 \le \ell \le M_L), \\
\text{Singlets:} &\quad \mathcal{X}_{b,R}^{(f)} \sim \mathbf{3}_{R,f,b} \; (1 \le b \le M_R+1), \quad \mathcal{X}_{m,L}^{(f)} \sim \mathbf{3}_{R,f,m} \; (1 \le m \le M_R).
\end{aligned}
\label{eq:quiver_site_charges}
\end{equation}

Every fermion transforms under a single site group, and both branches carry identical spurion content---one exact unbroken singlet bilinear and one nearest-neighbor bi-fundamental spurion per link (treated as formal bookkeeping spurions parameterizing quenched explicit symmetry-breaking disorder, such as frozen UV landscape fluxes, rather than dynamical flavon expectation values that would align onto degenerate or rank-1 Michel strata of a renormalizable potential):
\begin{itemize}
\item On the left-handed branch, $\overline{\Psi}_{\ell,R}\Psi_{\ell+1,L}$ is an exact $\text{U}(3)_{L,\ell+1}$ singlet, fixing $\mathbf{K}_{L,\ell} = \kappa_L m_{L,\ell}\mathbf{1}_3$ without spurions, whereas $\overline{\Psi}_{\ell,R}\mathbf{M}_{L,\ell}\Psi_{\ell,L}$ couples to a bi-fundamental spurion $\Phi_{L,\ell} \sim (\mathbf{3}_{L,\ell+1}, \overline{\mathbf{3}}_{L,\ell})$ ($\langle\Phi_{L,\ell}\rangle = m_{L,\ell}\mathbf{W}_{L,\ell}$), giving pure inverse transfer steps $\tilde{\mathbf{Y}}_{L,\ell} = \mathbf{M}_{L,\ell}^{-1}\mathbf{K}_{L,\ell} = \kappa_L \mathbf{W}_{L,\ell}^{-1}$.
\item On the right-handed branches, $\overline{\mathcal{X}}_{m,L}^{(f)}\mathcal{X}_{m,R}^{(f)}$ is an exact $\text{U}(3)_{R,f,m}$ singlet, fixing $\mathbf{M}_{R,m}^{(f)} = m_{R,m}\mathbf{1}_3$, whereas $\overline{\mathcal{X}}_{m,L}^{(f)}\mathbf{K}_{R,m}^{(f)}\mathcal{X}_{m+1,R}^{(f)}$ couples to $\Phi_{R,m}^{(f)} \sim (\mathbf{3}_{R,f,m}, \overline{\mathbf{3}}_{R,f,m+1})$ ($\langle\Phi_{R,m}^{(f)}\rangle = \kappa_R m_{R,m}\mathbf{W}_{f,m}$), giving pure forward steps $\tilde{\mathbf{Y}}_{R,m}^{(f)} = (\mathbf{M}_{R,m}^{(f)})^{-1}\mathbf{K}_{R,m}^{(f)} = \kappa_R \mathbf{W}_{f,m}$.
\end{itemize}
Geometrically, eqs.~\eqref{eq:messenger_lagrangian}--\eqref{eq:quiver_site_charges} define a single monotonically oriented directed acyclic pathway running from the $\text{SU}(2)_L$-singlet boundary through the Higgs portal ($\text{U}(3)_{R,f,1} = \text{U}(3)_{L,1} \equiv \text{U}(3)_0$) to the $\text{SU}(2)_L$-doublet boundary, with spurion arrows oriented from $\overline{\mathbf{3}}$ to $\mathbf{3}$:
\[
\text{U}(3)_{R,f,M_R+1}\,(f_R) \longrightarrow \cdots \longrightarrow \text{U}(3)_{R,f,1} \xrightarrow{\;H_f\;} \text{U}(3)_{L,1} \longrightarrow \cdots \longrightarrow \text{U}(3)_{L,M_L+1}\,(\psi_L),
\]
where $\text{SU}(2)_L$ gauge invariance forbids direct cross-branch shortcuts above the electroweak scale. Solving the zero-mode constraints along the arrows from $f_R$ toward $H_f$ multiplies forward, solving against the arrows from $\psi_L$ toward $H_f$ inverts, and monotonic acyclicity forbids mixed intra-branch words $\mathbf{W}_1 \mathbf{W}_2^{-1} \mathbf{W}_3$ without extra spurions, leaving only the overall singlet-to-doublet arrow orientation as a discrete chiral input. Likewise, in the Type-I seesaw sector ($M_L = 0, \, M_{\nu,D} = 1$), assigning $\nu_R \sim \mathbf{3}_{R,\nu,2}$ with the identical singlet-to-doublet link orientation $\Phi_{R,1}^{(\nu)} \sim (\mathbf{3}_0, \overline{\mathbf{3}}_{R,\nu,2})$ yields the forward Dirac factor $\mathbf{W}_\nu^{+1}$ coupled to $L_L \sim \mathbf{3}_0$, while a heavy singlet Majorana spurion $\Sigma_N \sim \overline{\mathbf{6}}_{R,\nu,2}$ generates $\boldsymbol{\mathcal{M}}_N^{-1}$ in $\boldsymbol{\kappa}_\nu^{\text{inv}} = \mathbf{W}_\nu \boldsymbol{\mathcal{M}}_N^{-1}\mathbf{W}_\nu^\top$ without extra SM-charged Dirac stages. Conceptually, eq.~\eqref{eq:messenger_lagrangian} realizes three-channel chiral zero-mode localization in theory space, generalizing single-channel Hermitian Anderson localization~\cite{CraigSutherland2018} without site-dependent generation attachments.

At $(M_Q, M_u, M_d, M_e) = (6, 8, 1, 9)$, propagating all 72 vector-like Dirac multiplets in 4D shifts the one-loop SM beta coefficients above $m_{L,R}$ by $(\Delta b_1, \Delta b_2, \Delta b_3) = (+252/5, +36, +42)$, inducing a two-loop gauge Landau pole~\cite{Jones1982,MachacekVaughn1983} at $\sim 30\text{--}50\,m_{L,R}$. Placing the messenger threshold at $m_{L,R} \sim 10^{17}\text{ GeV}\text{--}M_{\text{Planck}}$ keeps SM gauge couplings perturbative up to $M_{\text{Planck}}$, whereas lowering $m_{L,R}$ to $10\text{--}100\text{ TeV}$ for observable rare-decay or meson-mixing signals~\cite{Alonso2018,deSouzaVonGersdorff2020} would trigger a Landau pole below $10^7\text{ GeV}$, incompatible with $M_{\text{Maj}} \approx 1.07 \times 10^{15}\text{ GeV}$. Separating the charged-Yukawa matching scale $\Lambda_{\text{UV}} \sim m_{L,R}$ from $M_{\text{Maj}}$ shifts intra-sector Yukawa ratios and CKM angles by $\le 0.0065\text{ dex}$ under pure SM running between $M_{\text{Planck}}$ and $M_{\text{Maj}}$ (since $y_t(\mu) \approx 0.45$ is small in the UV), while suppressing dimension-6 SMEFT FCNC operators as $v^2/m_{L,R}^2 \lesssim 10^{-30}$.

Integrating out the heavy fermions in eq.~\eqref{eq:messenger_lagrangian} at $p^2 = 0$ yields the canonically normalized effective Yukawa matrix~\cite{vonGersdorff2017,deSouzaVonGersdorff2020}:
\begin{equation}
\begin{aligned}
\mathbf{Y}_f^{\text{4D}}(\Lambda_{\text{UV}}) &= Y_{0,f} \, \mathbf{Z}_L^{-1/2} \mathbf{T}_L \, \mathbf{T}_{R,f} \, \mathbf{Z}_{R,f}^{-1/2}, \\
\mathbf{T}_{L,(\ell)} &\equiv \left[\prod_{j=\ell}^{M_L} \left(\kappa_L \mathbf{W}_{L,j}^{-1}\right)\right]^{\!\dagger}, \qquad
\mathbf{T}_{R,f,(m)} \equiv \prod_{j=m}^{M_R} \left(\kappa_{R,f} \mathbf{W}_{f,j}\right),
\end{aligned}
\label{eq:exact_4D_messenger_yukawa}
\end{equation}
where $\mathbf{T}_L \equiv \mathbf{T}_{L,(1)}$, $\mathbf{T}_{R,f} \equiv \mathbf{T}_{R,f,(1)}$, $\mathbf{Z}_L = \mathbf{1}_3 + \sum_{\ell=1}^{M_L} \mathbf{T}_{L,(\ell)}\mathbf{T}_{L,(\ell)}^\dagger$, and $\mathbf{Z}_{R,f} = \mathbf{1}_3 + \sum_{m=1}^{M_R} \mathbf{T}_{R,f,(m)}^\dagger\mathbf{T}_{R,f,(m)}$. On the quark doublet branch ($M_L = M_Q$), identifying $\mathbf{W}_{Q,\ell} \equiv \mathbf{W}_{L,M_Q+1-\ell}^\dagger \sim \mathcal{G}_{\mathbb{C}}(3)$ gives $\kappa_L^{-M_Q}\mathbf{T}_L = \mathbf{B}_Q$. As $\kappa_{L,R} \to 0^+$, $\mathbf{Z}_{L,R} \to \mathbf{1}_3$ almost surely, recovering the pure $\text{GL}(3, \mathbb{C})$ walk of section~\ref{sec:pure_gl3_walk} (convergence is pointwise in realizations rather than uniform across $\text{GL}(3, \mathbb{C})$, since at any fixed $\kappa_L > 0$ the $\mathcal{O}(\kappa_L^{2M_Q})$ Pareto upper tail of $\tilde{b}_3$ reaches $\mathbf{Z}_L - \mathbf{1}_3 = \mathcal{O}(1)$, bounding $\sigma_k(\mathbf{Z}_L^{-1/2}\mathbf{T}_L) < 1$ and regularizing all polynomial moments). At finite hopping, perturbativity depends on the messenger mass profile. For hierarchical messenger masses ($m_{L,1} \ll m_{L,\ell>1}$, terminal dressing $\mathbf{Z}_L \simeq \mathbf{1}_3 + \mathbf{T}_L\mathbf{T}_L^\dagger$), $(\kappa_L, \kappa_R) = (0.40, 1.00)$ achieves $y_t(\Lambda_{\text{UV}}) = 0.485$ with perturbative Higgs-site coupling $|Y_{0,u}| \approx 2.3 < \sqrt{4\pi}$ at $(6, 0, 8, 1, 9; 1)$, whereas lowering hopping to $(0.30, 0.90)$ pushes $|Y_{0,u}| \approx 13.1 \gtrsim 4\pi$. For degenerate messenger masses ($m_{L,\ell} = m_L$), multi-site wavefunction dilution at $(0.40, 1.00)$ requires a semi-strong coupling $|Y_{0,u}| \approx 12.2 < 4\pi$ near the naive dimensional analysis unitarity ceiling, analogous to partial compositeness~\cite{PanicoWulzer2016}. Because $|Y_{0,u}| \propto \kappa_L^{-M_Q}$ prevents raising $M_Q$ or lowering $\kappa_L$ past $4\pi$ while right-handed saturation ($x_3 \gtrsim 1$) distorts $\mathcal{R}_{12/23}$ via eq.~\eqref{eq:exact_saturation_identity}, recalibrating the step counts at lepton $M_L = 0$ subject to $|Y_{0,u}| < 4\pi$ lowers the six-span residual only to $\text{RMS}_6^{\text{mass}} \approx 0.114\text{ dex}$ at $(7, 0, 9, 2, 10)$ ($|Y_{0,u}| \approx 2.6$, $\ln\hat{p}_{10} \approx -3.82\text{ nats}$) or $0.194\text{ dex}$ at the density peak $(6, 0, 10, 3, 9)$ ($|Y_{0,u}| \approx 2.7$, $\ln\hat{p}_{10} \approx -3.29\text{ nats}$, vs.\ $0.414\text{ dex}$ at $(6, 0, 8, 1, 9; 1)$). This remains $3\text{--}5\times$ larger in median residual than the pure $\text{GL}(3, \mathbb{C})$ walk while expanding the messenger sector from $72$ to $84$ SM-charged Dirac multiplets ($\Delta b_3 = +50$).

Finally, this 4D benchmark shows that both ultraviolet tensions---wavefunction dilution $\mathbf{Z}_{L,R} \neq \mathbf{1}_3$ and large positive gauge beta-function shifts $\Delta b_i > 0$---originate specifically from endowing the intermediate chain variables with propagating 4D gauge-covariant kinetic terms. Formally, the pure boundary product of section~\ref{sec:pure_gl3_walk} can be represented at $\Lambda_{\text{UV}}$ via zero-derivative chiral Grassmann Lagrange-multiplier spinors ($\chi_{L,0} \equiv \psi_L, \, \chi_{R,0}^{(f)} \equiv f_R$, indexed inward from $0$ at the SM boundaries to $M_{L,R}$ at the Higgs portal) with quenched random weights:
\[
\mathcal{L}_{\text{aux}} = \sum_{\ell=1}^{M_L} \overline{\lambda}_{R,\ell}\!\left(\mathbf{W}_{L,\ell}^\dagger\chi_{L,\ell} - \chi_{L,\ell-1}\right) + \sum_{k=1}^{M_R} \overline{\lambda}_{L,k}\!\left(\chi_{R,k}^{(f)} - \mathbf{W}_{f,M_R+1-k}\chi_{R,k-1}^{(f)}\right) + \text{h.c.},
\]
whose Berezin integral enforces exact functional delta constraints without heavy poles or 4D gauge-loop momenta ($\mathbf{Z}_L = \mathbf{Z}_{R,f} = \mathbf{1}_3$ and $\Delta b_1 = \Delta b_2 = \Delta b_3 = 0$). On 4D spacetime, however, $\mathcal{L}_{\text{aux}}$ serves only as a formal functional representation of the $\text{GL}(3, \mathbb{C})$ constraint rather than a radiatively natural 4D UV completion, because local 4D gauge and quiver symmetries permit marginal kinetic counterterms $\overline{\chi}i\gamma^\mu D_\mu \chi$ and $\overline{\lambda}i\gamma^\mu D_\mu \lambda$. Naturally forbidding 4D kinetic propagation instead requires ultraviolet completions in which the intermediate transfer variables reside in a gapped auxiliary sector that does not propagate in four-dimensional spacetime.

\section{Analytical theory of hybrid Ginibre products and quark-lepton mixing}\label{sec:analytical_theory}

\subsection{Iwasawa cumulants, Wishart repulsion, and double-coset Haar shifts}\label{sec:iwasawa_theory}

Let $\hat{\mathbf{Y}}_f = \mathbf{B}_L \mathbf{C}_R$ denote the $N_{\text{gen}} \times N_{\text{gen}}$ hybrid product of eqs.~\eqref{eq:Yu_product}--\eqref{eq:Ye_product}, where $\mathbf{B}_L = \prod_{\ell=1}^{M_L} \mathbf{W}_{L,\ell}^{-1}$ has ordered singular values $\tilde{b}_1 < \dots < \tilde{b}_{N_{\text{gen}}}$, $\mathbf{C}_R = \prod_{m=1}^{M_R} \mathbf{W}_{R,m}$ has ordered singular values $c_1 < \dots < c_{N_{\text{gen}}}$, and $\sigma_1(\hat{\mathbf{Y}}_f) < \dots < \sigma_{N_{\text{gen}}}(\hat{\mathbf{Y}}_f)$ are the ordered singular values of $\hat{\mathbf{Y}}_f$.

\paragraph{1. Reciprocal Iwasawa cocycle and polygamma cumulants.}
Orthogonalizing $\mathbf{W}_{R,m} \mathbf{Q}_{m-1}$ in reverse column order $k = N_{\text{gen}}, \dots, 1$ (projecting column $k$ orthogonal to columns $k+1, \dots, N_{\text{gen}}$) gives mutually independent radial increments $u_{m,k} \equiv N_{\text{gen}} r_{m, k}^2 \sim \operatorname{Gamma}(k, 1)$ whose logarithms $\ln u_{m,k}$ have cumulant-generating function $K_k(t) = \ln[\Gamma(k+t)/\Gamma(k)]$~\cite{Newman1986,Akemann2013}, yielding
\begin{equation}
\mathbb{E}\!\left[\ln r_{m, k}\right] = \frac{1}{2}\!\left[\psi(k) - \ln N_{\text{gen}}\right], \quad
\operatorname{Var}\!\left[\ln r_{m, k}\right] = \frac{1}{4}\psi'(k), \quad
\kappa_3\!\left[\ln r_{m, k}\right] = \frac{1}{8}\psi''(k) < 0,
\label{eq:forward_mean_var}
\end{equation}
where $\psi'(1) = \frac{\pi^2}{6} \approx 1.645$, $\psi'(2) = \frac{\pi^2}{6} - 1 \approx 0.645$, $\psi'(3) = \frac{\pi^2}{6} - \frac{5}{4} \approx 0.395$, and $\psi''(1) = -2\zeta(3) \approx -2.404$. Writing $\mathbf{B}_L = (\mathbf{W}_{L,M_L}\cdots\mathbf{W}_{L,1})^{-1} \equiv \mathbf{F}_L^{-1}$ expresses $\mathbf{B}_L$ as the inverse of a forward Ginibre product $\mathbf{F}_L$, so
\begin{equation}
\tilde{b}_k \equiv \sigma_k(\mathbf{B}_L) = \left[\sigma_{N_{\text{gen}} + 1 - k}(\mathbf{F}_L)\right]^{-1} \implies \ln \tilde{b}_k = -\ln \sigma_{N_{\text{gen}} + 1 - k}(\mathbf{F}_L),
\label{eq:exact_reciprocal_identity}
\end{equation}
and the ascending Iwasawa increments $\ln\tilde{r}_{\ell,k} \equiv -\ln r_{\ell, N_{\text{gen}}+1-k}(\mathbf{F}_L)$ have reversed odd cumulants:
\begin{equation}
\begin{aligned}
\mathbb{E}\!\left[\ln \tilde{r}_{\ell, k}\right] &= -\frac{1}{2}\!\left[\psi(N_{\text{gen}} + 1 - k) - \ln N_{\text{gen}}\right], \\
\operatorname{Var}\!\left[\ln \tilde{r}_{\ell, k}\right] &= \frac{1}{4}\psi'(N_{\text{gen}} + 1 - k), \qquad
\kappa_3\!\left[\ln \tilde{r}_{\ell, k}\right] = -\frac{1}{8}\psi''(N_{\text{gen}} + 1 - k) > 0.
\end{aligned}
\label{eq:inverse_mean_var}
\end{equation}

\paragraph{2. Exterior-norm identities, exact $M=1$ Wishart shifts, and double-coset Haar kernel.}
With SVDs $\mathbf{B}_L = \mathbf{U}_B \diag(\tilde{b}_1, \tilde{b}_2, \tilde{b}_3)\mathbf{V}_B^\dagger$ and $\mathbf{C}_R = \mathbf{U}_C \diag(c_1, c_2, c_3)\mathbf{V}_C^\dagger$, the relative unitary matrix $\boldsymbol{\Omega} \equiv \mathbf{V}_B^\dagger \mathbf{U}_C \sim \mu_{\text{Haar}}(\text{U}(3))$ is Haar-distributed and independent of $\{\tilde{b}_k, c_k\}$. Defining intra-block singular-value ratios $\vartheta_{L,ij} \equiv \tilde{b}_j/\tilde{b}_i < 1$ and $\vartheta_{R,ij} \equiv c_j/c_i < 1$ ($i > j$), applying the Cauchy-Binet formula to $\|\wedge^p \hat{\mathbf{Y}}_f\|_F$ ($p = 1, 2, 3$) and using cofactor duality $|\det\boldsymbol{\Omega}_{\{a,b\},\{c,d\}}|^2 = |\Omega_{6-a-b, 6-c-d}|^2$ on $\text{U}(3)$ yields the exact identities:
\begin{align}
\begin{split}
\frac{\left\|\hat{\mathbf{Y}}_f\right\|_F}{\tilde{b}_3 c_3} &= \sigma_3(\hat{\mathbf{Y}}_f)\frac{\sqrt{1 + \sigma_2^2/\sigma_3^2 + \sigma_1^2/\sigma_3^2}}{\tilde{b}_3 c_3} \\
&= \Bigl(|\Omega_{33}|^2 + \vartheta_{R,32}^2|\Omega_{32}|^2 + \vartheta_{R,31}^2|\Omega_{31}|^2 \\
&\qquad + \vartheta_{L,32}^2|\Omega_{23}|^2 + \vartheta_{L,31}^2|\Omega_{13}|^2 + R_{\text{cross},23}\Bigr)^{\!1/2},
\end{split} \label{eq:cb_p1} \\
\begin{split}
\frac{\left\|\wedge^2 \hat{\mathbf{Y}}_f\right\|_F}{\tilde{b}_2 \tilde{b}_3 c_2 c_3} &= \sigma_2(\hat{\mathbf{Y}}_f)\sigma_3(\hat{\mathbf{Y}}_f)\frac{\sqrt{1 + \sigma_1^2/\sigma_2^2 + \sigma_1^2/\sigma_3^2}}{\tilde{b}_2 \tilde{b}_3 c_2 c_3} \\
&= \Bigl(|\Omega_{11}|^2 + \vartheta_{R,21}^2|\Omega_{12}|^2 + \vartheta_{R,31}^2|\Omega_{13}|^2 \\
&\qquad + \vartheta_{L,21}^2|\Omega_{21}|^2 + \vartheta_{L,31}^2|\Omega_{31}|^2 + R_{\text{cross},12}\Bigr)^{\!1/2},
\end{split} \label{eq:cb_p2} \\
\sigma_1(\hat{\mathbf{Y}}_f)\sigma_2(\hat{\mathbf{Y}}_f)\sigma_3(\hat{\mathbf{Y}}_f) &= \left|\det\hat{\mathbf{Y}}_f\right| = \tilde{b}_1 \tilde{b}_2 \tilde{b}_3 c_1 c_2 c_3, \label{eq:cb_p3}
\end{align}
where $R_{\text{cross},23} \equiv \sum_{a,b\in\{1,2\}} \vartheta_{L,3a}^2 \vartheta_{R,3b}^2 |\Omega_{ab}|^2$ and $R_{\text{cross},12} \equiv \sum_{a,b\in\{2,3\}} \vartheta_{L,a1}^2 \vartheta_{R,b1}^2 |\Omega_{ab}|^2$. Consequently, $\mathbb{E}[\ln\sigma_k(\hat{\mathbf{Y}}_f)]$ combines the ordered drifts of $\mathbf{B}_L$ and $\mathbf{C}_R$ with an $\mathcal{O}(1)$ finite-$M$ shift:
\begin{equation}
\begin{aligned}
\mathbb{E}\!\left[\ln \sigma_k(\hat{\mathbf{Y}}_f)\right] &= \mu_k(M_L, M_R) + \Delta_k^{\text{rep}}(M_L, M_R), \\
\mu_k(M_L, M_R) &\equiv -\frac{M_L}{2}\psi(N_{\text{gen}} + 1 - k) + \frac{M_R}{2}\psi(k) + \frac{M_L - M_R}{2}\ln N_{\text{gen}},
\end{aligned}
\label{eq:exact_lyapunov_mean}
\end{equation}
and asymptotic variance and skewness growing linearly with step count~\cite{Newman1986,Akemann2013}:
\begin{equation}
\begin{aligned}
\operatorname{Var}\!\left[\ln\sigma_k(\hat{\mathbf{Y}}_f)\right] &= \frac{M_L}{4}\psi'(N_{\text{gen}} + 1 - k) + \frac{M_R}{4}\psi'(k) + \mathcal{O}(1), \\
\kappa_3\!\left[\ln\sigma_k(\hat{\mathbf{Y}}_f)\right] &= -\frac{M_L}{8}\psi''(N_{\text{gen}} + 1 - k) + \frac{M_R}{8}\psi''(k) + \mathcal{O}(1).
\end{aligned}
\label{eq:asymptotic_log_variance}
\end{equation}
Here $\Delta_k^{\text{rep}}(M_L, M_R)$ decomposes into intra-block Vandermonde shifts and the inter-block Haar shift,
\begin{equation}
\Delta_k^{\text{rep}}(M_L, M_R) = \Delta_{L, k}^{\text{SVD}}(M_L) + \Delta_{R, k}^{\text{SVD}}(M_R) + \left(1 - \delta_{M_L, 0}\right)\left(1 - \delta_{M_R, 0}\right) \Delta_k^{\text{Haar}}(M_L, M_R),
\label{eq:delta_rep_decomposition}
\end{equation}
each summing to zero by exact determinant conservation ($\sum_{k=1}^3 \Delta_{L,R,k}^{\text{SVD}}(M) = 0$ and $\sum_{k=1}^3 \Delta_k^{\text{Haar}}(M_L, M_R) = 0$):
\begin{enumerate}
\item[(a)] \emph{Closed-form $M=1$ Wishart Vandermonde shifts $\Delta_{R,k}^{\text{SVD}}(1)$:} By eq.~\eqref{eq:exact_reciprocal_identity}, $\Delta_{L,k}^{\text{SVD}}(M) = -\Delta_{R,4-k}^{\text{SVD}}(M)$ for all $M \ge 1$~\cite{Akemann2013,Forrester2014,IpsenKieburg2014,KuijlaarsZhang2014,KuijlaarsStivigny2014}. At $M = 1$, setting $\lambda_1 = x$, $\lambda_2 = x + u$, $\lambda_3 = x + u + v$ ($x, u, v > 0$) in the ordered Laguerre density of $3\mathbf{W}^\dagger\mathbf{W}$ gives $p(x, u, v) = \frac{1}{4}u^2 v^2 (u+v)^2 e^{-3x - 2u - v}$. Integrating via Frullani's identity yields the exact $M=1$ Vandermonde shifts $\Delta_{R,k}^{\text{SVD}}(1) \equiv \mathbb{E}[\ln c_k] - \frac{1}{2}[\psi(k) - \ln 3]$:
\begin{equation}
\begin{aligned}
\Delta_{R,1}^{\text{SVD}}(1) &= -\frac{1}{2}\ln 3 \approx -0.5493\text{ nats} \;\; (-0.2386\text{ dex}), \\
\Delta_{R,2}^{\text{SVD}}(1) &= \ln 3 - \frac{3}{2}\ln 2 + \frac{3}{64} \approx +0.1058\text{ nats} \;\; (+0.0459\text{ dex}), \\
\Delta_{R,3}^{\text{SVD}}(1) &= \frac{3}{2}\ln 2 - \frac{1}{2}\ln 3 - \frac{3}{64} \approx +0.4435\text{ nats} \;\; (+0.1926\text{ dex}).
\end{aligned}
\label{eq:exact_m1_vandermonde}
\end{equation}
\item[(b)] \emph{Double-coset $\text{U}(3)/(\text{U}(2)\times \text{U}(1))$ Haar interface kernel $\mathcal{J}(s)$:} Under left- and right-multiplication $\boldsymbol{\Omega} \mapsto \diag(\mathbf{U}_L, 1)\,\boldsymbol{\Omega}\,\diag(\mathbf{U}_R^\dagger, 1)$ with independent Haar matrices $\mathbf{U}_L, \mathbf{U}_R \in \text{U}(2)$, Haar bi-invariance on $\text{U}(3)$ preserves $x \equiv |\Omega_{33}|^2 \sim \operatorname{Beta}(1, 2)$ ($p(x) = 2(1-x)$ on $[0, 1]$) while rotating $(\Omega_{13}, \Omega_{23})^\top$ and $(\Omega_{31}, \Omega_{32})$ independently and uniformly on spheres of radius $\sqrt{1-x}$ in $\mathbb{C}^2$. This immediately proves $|\Omega_{32}|^2 = (1-x)u$, $|\Omega_{31}|^2 = (1-x)(1-u)$, $|\Omega_{23}|^2 = (1-x)v$, and $|\Omega_{13}|^2 = (1-x)(1-v)$ with $u, v \stackrel{\text{i.i.d.}}{\sim} \operatorname{Uniform}(0, 1)$ independent of $x$ (and analogously around $x' \equiv |\Omega_{11}|^2$). Integrating over $x \in [0, 1]$ at fixed $s_{ij}(u,v) \equiv \vartheta_{R,ij}^2 u + \vartheta_{R,31}^2(1-u) + \vartheta_{L,ij}^2 v + \vartheta_{L,31}^2(1-v)$ gives the exact double-coset kernel $\mathcal{J}(s)$:
\begin{equation}
\begin{aligned}
\int_0^1 (1-x)\ln\!\left[x + (1-x)s\right]\dd x &= -\frac{3}{4} + \mathcal{J}(s), \\
\mathcal{J}(s) \equiv -\frac{s}{2(1-s)} - \frac{s(2-s)\ln s}{2(1-s)^2} &= \frac{\dd}{\dd s}\!\left[-\frac{s^2 \ln s}{2(1-s)}\right] > 0,
\end{aligned}
\label{eq:exact_double_coset_integral}
\end{equation}
which is $C^\infty$-smooth across $s = 1$ ($\mathcal{J}(s) = \frac{3}{4} + \frac{1}{3}(s-1) - \frac{1}{8}(s-1)^2 + \dots$) and strictly concave in linear $s > 0$ ($\mathcal{J}''(s) = -\int_0^1 (1-x)^3[x+(1-x)s]^{-2}\dd x < 0$); conversely, because $\ln[x + (1-x)s_{ij}(u,v)]$ is a multivariate log-sum-exp function of $\ln\vartheta \in \mathbb{R}^4$, both $\mathcal{J}(s_{ij}(u,v))$ and $\mathcal{I}_{2,ij}$ are strictly jointly convex in the logarithmic variables $\ln\vartheta$ everywhere, so $\mathbb{E}[\mathcal{I}_{2,ij}]$ exceeds $\mathcal{I}_{2,ij}(\operatorname{Med}[\vartheta_{L,R}])$ by $\sim 0.02\text{ dex}$ via Jensen's inequality. Defining its $(u,v)$ integral
\begin{equation}
\mathcal{I}_{2,ij} \equiv \int_0^1 \dd u \int_0^1 \dd v \, \mathcal{J}\!\left(s_{ij}(u,v)\right) \xrightarrow{\vartheta_{L,ij}, \vartheta_{R,31} \to 0} -\frac{\vartheta_{R,ij}^2 \ln\vartheta_{R,ij}}{1 - \vartheta_{R,ij}^2} \equiv \mathcal{I}\!\left(\vartheta_{R,ij}\right),
\label{eq:I2_definition}
\end{equation}
eqs.~\eqref{eq:cb_p1}--\eqref{eq:cb_p3} yield the finite-$M$ Haar shifts:
\begin{equation}
\begin{aligned}
\Delta_3^{\text{Haar}} &= -\frac{3}{4} + \mathbb{E}\!\left[\mathcal{I}_{2,32}\right] - \eta_{23}, \qquad
\Delta_1^{\text{Haar}} = +\frac{3}{4} - \mathbb{E}\!\left[\mathcal{I}_{2,21}\right] + \eta_{12}, \\
\Delta_2^{\text{Haar}} &= \mathbb{E}\!\left[\mathcal{I}_{2,21} - \mathcal{I}_{2,32}\right] + \eta_{23} - \eta_{12},
\end{aligned}
\label{eq:haar_interface_shifts}
\end{equation}
where $\eta_{23} = \mathcal{O}(\vartheta_{L,32}^2\vartheta_{R,32}^2 + \sigma_2^2/\sigma_3^2)$ and $\eta_{12} = \mathcal{O}(\vartheta_{L,21}^2\vartheta_{R,21}^2 + \sigma_1^2/\sigma_2^2)$ are the subleading exterior-norm and cross-term remainders. Dropping $\eta_{23}, \eta_{12}$ defines the leading approximation $\Delta_k^{\text{Haar,anal}}$, which for $k = (1, 2, 3)$ approaches $(+\frac{3}{4}, 0, -\frac{3}{4})\text{ nats} = (+0.3257, 0, -0.3257)\text{ dex}$ (so $\Delta_{31}^{\text{Haar}} \equiv \Delta_3^{\text{Haar}} - \Delta_1^{\text{Haar}} \to -0.6514\text{ dex}$) as $\vartheta_{L,R} \to 0$.
\end{enumerate}

\begin{figure}[t]
\centering
\includegraphics[width=\textwidth]{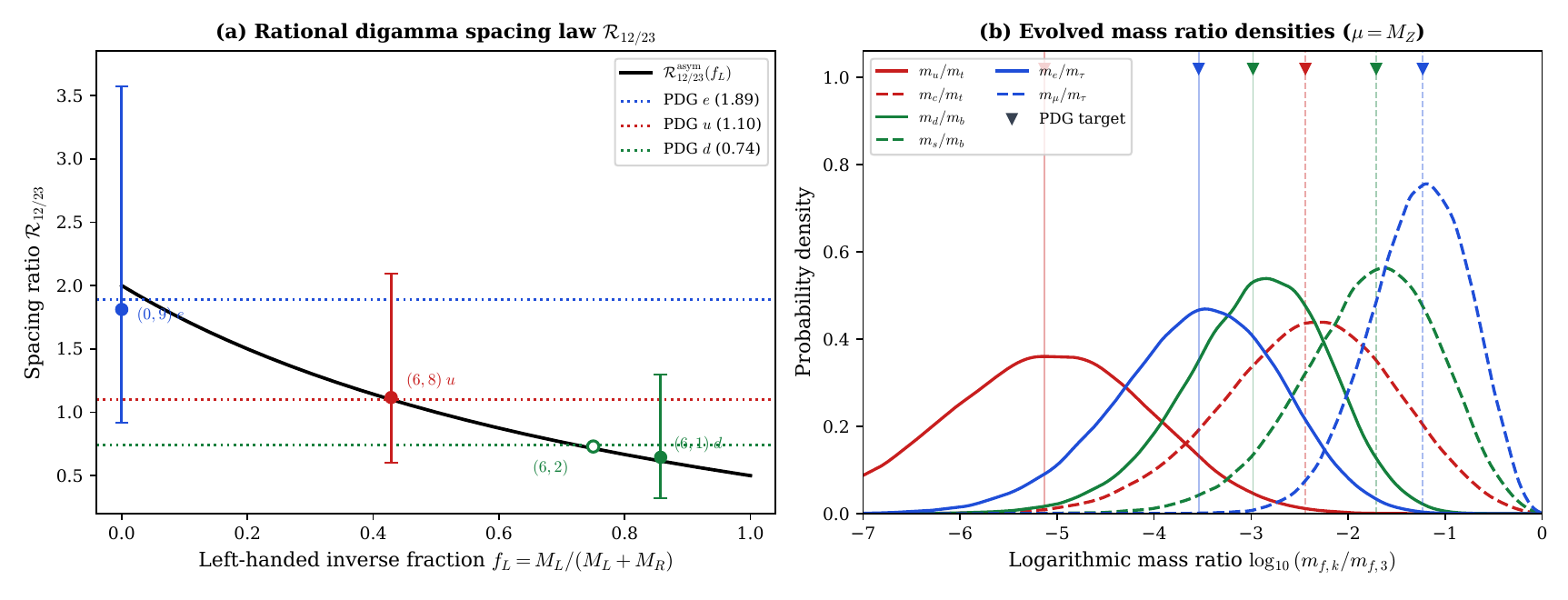}
\caption{(a) Rational asymptotic spacing law $\mathcal{R}_{12/23}^{\text{asym}}(M_L, M_R) = (M_L + 2M_R)/(2M_L + M_R)$ versus $f_L = M_L/(M_L + M_R)$, compared with $N = 10^5$ RGE-evolved medians, $68\%$ intervals $[p_{16}, p_{84}]$, and PDG targets~\cite{PDG2024} for charged leptons $(0, 9)$, up quarks $(6, 8)$, and down quarks $(6, 1)$ (open circle: $M_d = 2$). (b) Evolved probability densities of $\log_{10}(m_{f,1}/m_{f,3})$ (solid) and $\log_{10}(m_{f,2}/m_{f,3})$ (dashed) at $\mu = M_Z$ from $N = 10^5$ Monte Carlo draws alongside vertical PDG targets (downward triangles), exhibiting negative logarithmic skewness toward smaller ratios.}
\label{fig:spacing_and_spectra}
\end{figure}

For $N_{\text{gen}} = 3$, eq.~\eqref{eq:exact_lyapunov_mean} gives the expected logarithmic mass spans
\begin{equation}
\begin{aligned}
\mathbb{E}\!\left[\ln\!\left(\frac{m_3}{m_1}\right)\right] &= \frac{3}{4}\left(M_L + M_R\right) + \Delta_{31}^{\text{rep}}, \\
\mathbb{E}\!\left[\ln\!\left(\frac{m_3}{m_2}\right)\right] &= \frac{1}{2} M_L + \frac{1}{4} M_R + \Delta_{32}^{\text{rep}}, \qquad
\mathbb{E}\!\left[\ln\!\left(\frac{m_2}{m_1}\right)\right] = \frac{1}{4} M_L + \frac{1}{2} M_R + \Delta_{21}^{\text{rep}},
\end{aligned}
\label{eq:log_mass_span_13}
\end{equation}
and the rational asymptotic spacing ratio (figure~\ref{fig:spacing_and_spectra}(a)):
\begin{equation}
\mathcal{R}_{12/23}^{\text{asym}}(M_L, M_R) \equiv \frac{\mu_2(M_L, M_R) - \mu_1(M_L, M_R)}{\mu_3(M_L, M_R) - \mu_2(M_L, M_R)} = \frac{M_L + 2M_R}{2M_L + M_R} \in [0.5, \, 2.0].
\label{eq:hybrid_spacing_ratio}
\end{equation}
Algebraically, the asymptotic drifts in eq.~\eqref{eq:log_mass_span_13} map onto an \emph{emergent} FN charge lattice with effective spurion $\epsilon_{\text{eff}} = e^{-1/4} \approx 0.779$ and inter-generational charge increments $(\Delta q_{L,12}^{\text{eff}}, \Delta q_{L,23}^{\text{eff}}) = (M_L, 2M_L)$ and $(\Delta q_{R,12}^{\text{eff}}, \Delta q_{R,23}^{\text{eff}}) = (2M_R, M_R)$---equivalently, at $M_Q = 6$, left-handed charges $q_Q^{\text{eff}} = (3, 2, 0)$ in units of the Wolfenstein-scale factor $e^{-6/4} = 0.223 \approx \epsilon_{\text{FN}}$. Physically, however, horizontal $\text{U}(1)_{\text{FN}}$ models break generational symmetry explicitly by assigning $(q_{f,1}, q_{f,2}, q_{f,3})$ by hand, whereas here the $(1,2)$ and $(2,1)$ gap geometry emerges dynamically from Gram-Schmidt subspace dimensions ($k = 1, 2, 3$) in a flavor-anarchic $\text{U}(3)^5$-invariant ensemble without generation-dependent charges, accompanied by parameter-free finite-$M$ shifts $\Delta_{ij}^{\text{rep}}$ and correlated CKM and mass fluctuations across $\mathbf{B}_Q$.

\subsection{Leading-order \texorpdfstring{$F(2,2)$}{F(2,2)} CKM mixing, CP phase, and seesaw congruence}\label{sec:ckm_pmns_theory}

\paragraph{1. Wolfenstein CKM alignment and $F(2,2)$ Schur-complement minors.}
For $\hat{\mathbf{Y}}_q = \mathbf{B}_Q\mathbf{C}_q$ ($q \in \{u, d\}$) with shared bridge $\mathbf{B}_Q = \mathbf{U}_B \boldsymbol{\Sigma}_B \mathbf{V}_B^\dagger$ ($\boldsymbol{\Sigma}_B = \diag(\tilde{b}_1, \tilde{b}_2, \tilde{b}_3)$), the left-handed Gram matrix in the $\mathbf{U}_B$ basis is $\widetilde{\mathbf{H}}_q \equiv \mathbf{U}_B^\dagger \hat{\mathbf{Y}}_q \hat{\mathbf{Y}}_q^\dagger \mathbf{U}_B = \boldsymbol{\Sigma}_B \mathbf{K}_q \boldsymbol{\Sigma}_B$, where $\mathbf{K}_q = \boldsymbol{\Omega}_q \diag(c_{q,1}^2, c_{q,2}^2, c_{q,3}^2)\boldsymbol{\Omega}_q^\dagger$ and $\boldsymbol{\Omega}_q \equiv \mathbf{V}_B^\dagger \mathbf{U}_{C,q} \sim \mu_{\text{Haar}}(\text{U}(3))$. Writing $\widetilde{H}_{q,i3}/\widetilde{H}_{q,33} = (\tilde{b}_i/\tilde{b}_3)w_{q,i3}$ ($i \in \{1, 2\}$) and the $2 \times 2$ Schur complement $\widetilde{H}_{q,12}^{\text{eff}}/\widetilde{H}_{q,22}^{\text{eff}} = (\tilde{b}_1/\tilde{b}_2)w_{q,12}$~\cite{vonGersdorff2019} gives the Gram-minor ratios:
\begin{align}
\begin{split}
w_{q,i3}\!\left(\vartheta_{q,32}, \vartheta_{q,31}\right) &= \frac{\Omega_{q,i3}\Omega_{q,33}^* + \vartheta_{q,32}^2\Omega_{q,i2}\Omega_{q,32}^* + \vartheta_{q,31}^2\Omega_{q,i1}\Omega_{q,31}^*}{\left|\Omega_{q,33}\right|^2 + \vartheta_{q,32}^2\left|\Omega_{q,32}\right|^2 + \vartheta_{q,31}^2\left|\Omega_{q,31}\right|^2} \\
&\xrightarrow{\vartheta_{q,32}, \vartheta_{q,31} \to 0} \frac{\Omega_{q,i3}}{\Omega_{q,33}},
\end{split} \label{eq:wq_i3_regularized} \\
\begin{split}
w_{q,12}\!\left(\vartheta_{q,21}, \vartheta_{q,31}\right) &= \frac{-\Omega_{q,21}^*\Omega_{q,11} - \vartheta_{q,21}^2 \Omega_{q,22}^*\Omega_{q,12} - \vartheta_{q,31}^2 \Omega_{q,23}^*\Omega_{q,13}}{\left|\Omega_{q,11}\right|^2 + \vartheta_{q,21}^2 \left|\Omega_{q,12}\right|^2 + \vartheta_{q,31}^2 \left|\Omega_{q,13}\right|^2} \\
&\xrightarrow{\vartheta_{q,21}, \vartheta_{q,31} \to 0} -\frac{\Omega_{q,21}^*}{\Omega_{q,11}^*}.
\end{split} \label{eq:wq_12_regularized}
\end{align}
In the hierarchical limit $\vartheta_{q,32}, \vartheta_{q,21} \to 0$, $(|\Omega_{q,i3}|^2, |\Omega_{q,33}|^2) \sim \operatorname{Dirichlet}(1,1,1)$ implies that $u \equiv |w_{q,ij}(0,0)|^2$ follows the exact Fisher-Snedecor $F(2,2)$ law:
\begin{equation}
P\!\left(\left|w_{q,ij}(0,0)\right|^2 \le u\right) = \frac{u}{1 + u}, \quad
p\!\left(\left|w_{q,ij}(0,0)\right|^2 = u\right) = \frac{1}{(1 + u)^2}, \quad
\operatorname{Med}\!\left[\left|w_{q,ij}(0,0)\right|\right] = 1.
\label{eq:exact_F22_distribution}
\end{equation}
Factoring $\mathbf{U}_{qL} \simeq \mathbf{U}_B \mathbf{U}_{q,(23,13)}\mathbf{U}_{q,(12)}$ at leading hierarchical order with $z_{q,ij} \equiv (\tilde{b}_i/\tilde{b}_j)w_{q,ij}$, $\mathcal{D}_{q,ij} \equiv \sqrt{1 + |z_{q,ij}|^2}$, and $\mathcal{D}_{q,23,13} \equiv \sqrt{1 + |z_{q,23}|^2 + |z_{q,13}|^2}$ yields the unitarity-bounded leading-order CKM approximations~\cite{vonGersdorff2019}:
\begin{align}
\left|\left(\mathbf{V}_{\text{CKM}}\right)_{ij}\right| &\simeq \frac{(\tilde{b}_i/\tilde{b}_j)\left|w_{d,ij} - w_{u,ij}\right|}{\mathcal{D}_{u,ij}\,\mathcal{D}_{d,ij}} \le 1 \quad \text{for } (i, j) \in \left\{(1, 2), (2, 3)\right\}, \label{eq:ckm_alignment_bound} \\
\left|\left(\mathbf{V}_{\text{CKM}}\right)_{13}\right| &\simeq \frac{(\tilde{b}_1/\tilde{b}_3)\left|\left(w_{d,13} - w_{u,13}\right) - w_{u,12}\left(w_{d,23} - w_{u,23}\right)\right|}{\mathcal{D}_{u,12}\,\mathcal{D}_{u,23,13}\,\mathcal{D}_{d,23,13}} \le 1, \label{eq:ckm_Vub_interference}
\end{align}
where column orthogonality of $\boldsymbol{\Omega}_u$ collapses $-w_{u,13}(0,0) + w_{u,12}(0,0)w_{u,23}(0,0) = +\Omega_{u,31}^*/\Omega_{u,11}^*$ to a single $F(2,2)$ ratio. All Monte Carlo observables in section~\ref{sec:monte_carlo_audit} are computed from exact numerical $3 \times 3$ SVDs; at $(6, 8, 1)$, eqs.~\eqref{eq:ckm_alignment_bound}--\eqref{eq:ckm_Vub_interference} match the UV SVD medians to $< 0.007\text{ dex}$.

\paragraph{2. Haar PMNS anarchy ($M_L = 0$), seesaw Takagi congruence, and two-term CP phase.}
At $M_L = 0$, left-unitary invariance of $\mathbf{W}_{e,1}$ ensures $\mathbf{U}_{\text{PMNS}} \sim \mu_{\text{Haar}}(\text{U}(3))$, with $|U_{e3}|^2 \sim \operatorname{Beta}(1, 2)$ and $\sin^2\theta_{12,23}^{\text{PMNS}} \sim \operatorname{Uniform}(0, 1)$, giving $\operatorname{Med}_{\text{Haar}}[\sin\theta_{12,23}^{\text{PMNS}}] = 1/\sqrt{2} \approx 0.7071$ and $\operatorname{Med}_{\text{Haar}}[\sin\theta_{13}^{\text{PMNS}}] = \sqrt{1 - 1/\sqrt{2}} \approx 0.5412$~\cite{HallMurayamaWeiner2000}. In the Type-I seesaw random-matrix ensemble $\boldsymbol{\kappa}_\nu^{\text{inv}} = \mathbf{W}_\nu \boldsymbol{\mathcal{M}}_N^{-1} \mathbf{W}_\nu^\top$~\cite{BaiTorroba2012}, writing the SVD $\mathbf{W}_\nu = \mathbf{U}_\nu \boldsymbol{\Sigma}_\nu \mathbf{V}_\nu^\dagger$ and Takagi factorization $\boldsymbol{\mathcal{M}}_N^{-1} = \mathbf{U}_N \widetilde{\boldsymbol{\Sigma}}_N \mathbf{U}_N^\top$ ($\widetilde{\boldsymbol{\Sigma}}_N = \diag(\tilde{\sigma}_{N,1}, \tilde{\sigma}_{N,2}, \tilde{\sigma}_{N,3})$ with $\tilde{\sigma}_{N,k} \equiv \sigma_{N,4-k}^{-1}$), symmetric congruence across $\boldsymbol{\Omega}_\nu \equiv \mathbf{V}_\nu^\dagger \mathbf{U}_N \sim \mu_{\text{Haar}}(\text{U}(3))$,
\begin{equation}
\boldsymbol{\kappa}_\nu^{\text{inv}} = \mathbf{U}_\nu \left(\boldsymbol{\Sigma}_\nu \boldsymbol{\Omega}_\nu \widetilde{\boldsymbol{\Sigma}}_N \boldsymbol{\Omega}_\nu^\top \boldsymbol{\Sigma}_\nu\right) \mathbf{U}_\nu^\top,
\label{eq:takagi_congruence_seesaw}
\end{equation}
doubles the Dirac radial variance $\operatorname{Var}[\ln(r_{\nu,k}^2)] = \psi'(k)$. Exact Frullani integration of the ordered Takagi density $p(x,u,v) = 4uv(u+v)e^{-3x-2u-v}$ of $\frac{3}{2}\sigma_{N,k}^2$ gives
\[
\begin{aligned}
\mathbb{E}\!\left[\ln\tilde{\sigma}_{N,k}\right] &= \left(-\frac{1}{2}\psi(1)-\frac{3}{4},\; -\frac{1}{2}\psi(1)-\frac{3}{4}+\frac{1}{2}\ln 3,\; -\frac{1}{2}\psi(1)+\ln 3-\frac{1}{2}\ln 2\right) \\
&\approx (-0.4614, +0.0879, +1.0406)\text{ nats},
\end{aligned}
\]
corresponding to $\mathbb{E}[\log_{10}\tilde{\sigma}_{N,k}] \approx (-0.2004, +0.0382, +0.4519)\text{ dex}$ and yielding a median splitting ratio $\operatorname{Med}[\log_{10}(\Delta m_{21}^2/|\Delta m_{31}^2|)] = -1.219\text{ dex}$ after $-0.31\text{ dex}$ of symmetric congruence compression.

For CP violation ($J_{\text{CP}} \equiv \Imop(V_{12} V_{23} V_{13}^* V_{22}^*)$~\cite{Jarlskog1985}), expanding eqs.~\eqref{eq:ckm_alignment_bound}--\eqref{eq:ckm_Vub_interference} in the rephasing-invariant Jarlskog quartet (using $V_{cs} = 1 + \mathcal{O}(\tilde{b}_1^2/\tilde{b}_2^2, \tilde{b}_2^2/\tilde{b}_3^2)$ in the Cholesky basis and $\arg(+V_{us}V_{cb}V_{ub}^*V_{cs}^*) = \delta_{\text{CKM}} + \mathcal{O}(s_{12}s_{23}s_{13})$ in the PDG convention) in terms of $r_{12} e^{i\alpha_{12}} \equiv w_{d,12}/w_{u,12}$ and $r_{13} e^{i\phi} \equiv -(w_{d,13}-w_{u,13})/[w_{u,12}(w_{d,23}-w_{u,23})]$ gives the leading-order two-term CKM phase decomposition:
\begin{equation}
\begin{aligned}
\frac{V_{ub}V_{cs}}{V_{us}V_{cb}} &\simeq \frac{1 + r_{13} e^{i\phi}}{1 - r_{12} e^{i\alpha_{12}}} \\
\implies \delta_{\text{CKM}} &\simeq \arg\!\left(1 - r_{12} e^{i\alpha_{12}}\right) - \arg\!\left(1 + r_{13} e^{i\phi}\right) \pmod{2\pi}.
\end{aligned}
\label{eq:analytical_sin_delta_ckm}
\end{equation}
Finite-step regularization at $M_d = 1$ gives $\operatorname{Med}[r_{12}] \approx 0.64 < 1$ alongside $\operatorname{Med}[r_{13}] \approx 1.02$, yielding $\operatorname{Med}[|\sin\delta_{\text{CKM}}|] = 0.612$. On $\mu_{\text{Haar}}(\text{U}(3))$ ($M_L = 0$), direct integration over the PDG-parameterization Haar measure $2(1-w)\,\dd u\,\dd v\,\dd w\,\frac{\dd\delta}{2\pi}$ for $u \equiv \sin^2\theta_{12}^{\text{PMNS}}$, $v \equiv \sin^2\theta_{23}^{\text{PMNS}}$, $w \equiv \sin^2\theta_{13}^{\text{PMNS}} \in [0, 1]$ and $\delta \equiv \delta_{\text{CP}}^{\text{PMNS}} \in [0, 2\pi)$ gives the exact Haar moments~\cite{DunklZyczkowski2009}:
\begin{equation}
\mathbb{E}_{\text{Haar}}\!\left[\left(J_{\text{CP}}^{\text{PMNS}}\right)^2\right] = \frac{1}{720}, \quad
\mathbb{E}_{\text{Haar}}\!\left[\left|J_{\text{CP}}^{\text{PMNS}}\right|\right] = \frac{\pi}{105} \approx 0.0299, \quad
\operatorname{Med}_{\text{Haar}}\!\left[\left|J_{\text{CP}}^{\text{PMNS}}\right|\right] = 0.0254.
\label{eq:jarlskog_pmns}
\end{equation}

\begin{figure}[t]
\centering
\includegraphics[width=\textwidth]{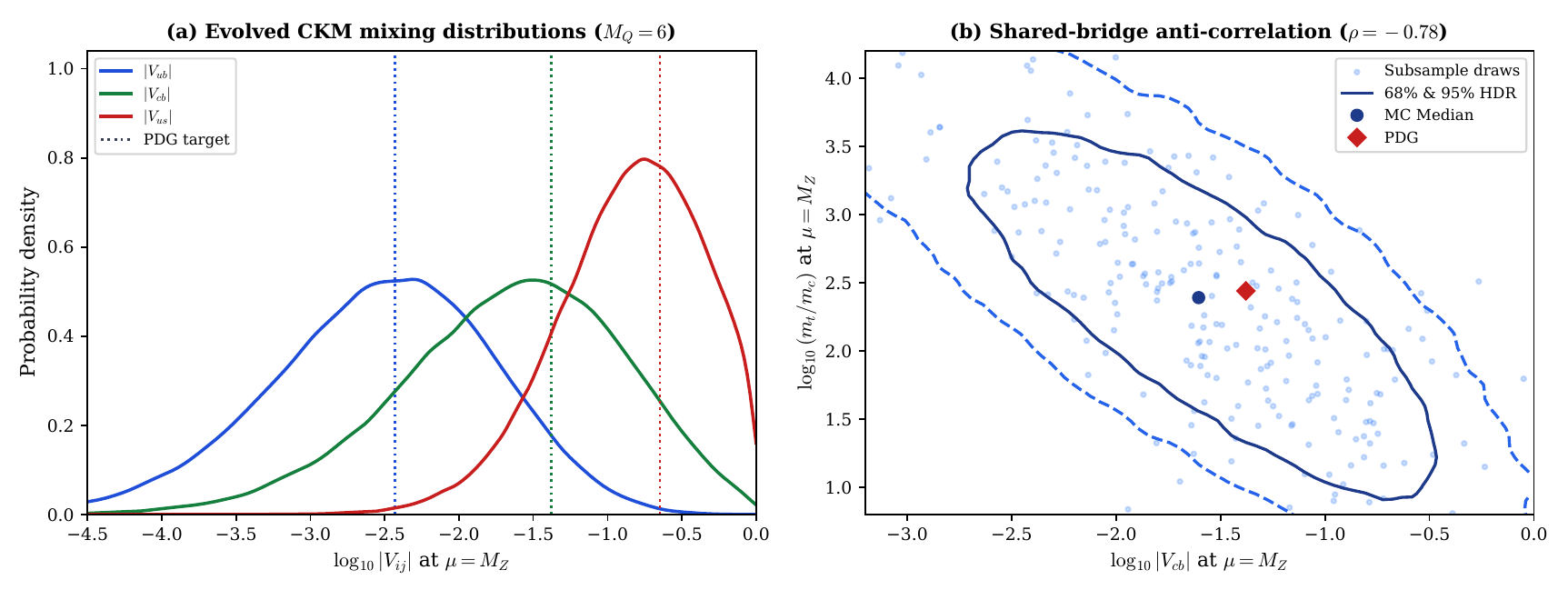}
\caption{(a) Evolved probability densities of $\log_{10}|V_{us}|$, $\log_{10}|V_{cb}|$, and $\log_{10}|V_{ub}|$ at $\mu = M_Z$ from $N = 10^5$ realizations at $(M_Q, M_u, M_d) = (6, 8, 1)$ (incorporating the downward electroweak running of $|V_{cb}|$ and $|V_{ub}|$) versus PDG values (dotted vertical lines). (b) Joint $68\%$ and $95\%$ highest-density prior regions of $\log_{10}(m_t/m_c)$ versus $\log_{10}|V_{cb}|$ ($\rho = -0.78$) induced by the shared quark bridge $\mathbf{B}_Q$.}
\label{fig:ckm_and_correlations}
\end{figure}

\subsection{Step-count calibration and finite-\texorpdfstring{$M$}{M} span verification}\label{sec:diophantine_calibration}

Treating the six sector pathway lengths $(M_Q, M_L, M_u, M_d, M_e; M_{\nu,D}) \in \mathbb{Z}_{\ge 0}^6$ as discrete ultraviolet pathway inputs (analogous to topological or flux integers rather than algebraic functions of SM gauge quantum numbers), calibration to the SM flavor structure proceeds as follows:
\begin{enumerate}
\item \emph{Leptons ($M_L = 0, \, M_e = 9, \, M_{\nu,D} = 1$):} Large PMNS mixing and $\mathcal{R}_{12/23}^{(e)} = 1.89 \approx 2.00$ select $M_L = 0$, while $\ln(m_\tau/m_e) = 8.15$ fixes $M_e = 9$ ($\frac{3}{4}M_e + \Delta_{R,31}^{\text{SVD}}(9) = 8.22\text{ nats} = 3.571\text{ dex}$), giving evolved medians $\operatorname{Med}[\log_{10}(m_\tau/m_e)] = 3.515 \pm 0.004$ (PDG $3.54$), $\operatorname{Med}[\log_{10}(m_\tau/m_\mu)] = 1.246 \pm 0.002$ (PDG $1.23$), and $\operatorname{Med}[\mathcal{R}_{12/23}^{(e)}] = 1.806 \pm 0.005$. With $M_{\nu,D} = 1$ in $\boldsymbol{\kappa}_\nu^{\text{inv}} = \mathbf{W}_\nu \boldsymbol{\mathcal{M}}_N^{-1}\mathbf{W}_\nu^\top$, anchoring $\sqrt{|\Delta m_{31}^2|} = 50.1\text{ meV}$ gives the Majorana seesaw scale
\begin{equation}
\left(\frac{M_{\text{Maj}}}{c_\nu^2}\right)_{\text{tree}}^{\text{inv}} \approx 1.61 \times 10^{15}\text{ GeV}, \qquad
\left(\frac{M_{\text{Maj}}}{c_\nu^2}\right)_{\text{1-loop}}^{\text{inv}} \approx 1.07 \times 10^{15}\text{ GeV},
\label{eq:Lambda_UV_weinberg}
\end{equation}
whereas $M_{\nu,D} = 0$ ($\boldsymbol{\kappa}_\nu = \boldsymbol{\mathcal{M}}_N^{-1}$) under-predicts the solar-to-atmospheric hierarchy ($\operatorname{Med}[\log_{10}(\Delta m_{21}^2/|\Delta m_{31}^2|)] = -0.93\text{ dex}$, $\operatorname{Med}[\Sigma m_\nu] = 87.7\text{ meV}$) and $M_{\nu,D} = 2$ shifts $\operatorname{Med}[\log_{10}(\Delta m_{21}^2/|\Delta m_{31}^2|)]$ to $-1.68\text{ dex}$ ($\operatorname{Med}[\Sigma m_\nu] = 58.3\text{ meV}$) at the cost of an extra heavy singlet messenger stage and a broader $68\%$ spread ($[-2.75, -0.84]$ vs.\ $[-2.04, -0.60]\text{ dex}$ at minimal $M_{\nu,D} = 1$).
\item \emph{Quarks ($M_Q \in \{5, 6\}, \, M_u = 8, \, M_d \in \{1, 2\}$):} Matching $\ln|V_{us}| \sim -\frac{1}{4}M_Q$ and $\ln|V_{cb}| \sim -\frac{1}{2}M_Q$ selects $M_Q \in \{5, 6\}$. At $M_Q = 6$, eq.~\eqref{eq:hybrid_spacing_ratio} matches $\mathcal{R}_{12/23}^{(u)} = 1.10$ at $M_u = 8$ ($\mathcal{R}_{12/23}^{\text{asym}}(6, 8) = 22/20 = 1.10$, evolved median $1.117 \pm 0.003$) and reproduces the up-quark spans $5.111 \pm 0.005$ (PDG $5.13$) and $2.393 \pm 0.004$ (PDG $2.44$). For down quarks ($\mathcal{R}_{12/23}^{(d)} = 0.74 < 1$), $M_d = 1$ gives $\mathcal{R}_{12/23}^{\text{asym}}(6, 1) = 8/13 \approx 0.615$, $\mathbb{P}(\mathcal{R}_{12/23}^{(d)} < 1) = 73.8\%$, and evolved spans $2.911 \pm 0.003$ (PDG $2.98$) and $1.737 \pm 0.003$ (PDG $1.71$).
\item \emph{Double-coset Haar verification:} Evaluating eq.~\eqref{eq:haar_interface_shifts} numerically on a $20 \times 20$ Gauss-Legendre grid confirms close agreement with exact Monte Carlo shifts ($\pm 0.003\text{ dex}$ standard error): at $(6, 1)$, $\Delta_k^{\text{Haar,anal}}(6, 1) = (+0.2255, -0.0352, -0.1903)\text{ dex}$ ($\Delta_{31}^{\text{Haar,anal}} = -0.4157\text{ dex}$) versus $\Delta_{31}^{\text{Haar,MC}} = -0.421\text{ dex}$; at $(6, 8)$, $\Delta_{31}^{\text{Haar,anal}}(6, 8) = -0.6018\text{ dex}$ versus $\Delta_{31}^{\text{Haar,MC}} = -0.603\text{ dex}$ (table~\ref{tab:additive_span_decomposition}).
\end{enumerate}

\begin{table}[t]
\centering
\setlength{\tabcolsep}{4.5pt}
\resizebox{\textwidth}{!}{%
\begin{tabular}{llcccccccc}
\toprule
Sector $f$ & $(M_L, M_R)$ & $\mu_{31}^{\text{Iwasawa}}$ & $\Delta_{L,31}^{\text{SVD}}$ & $\Delta_{R,31}^{\text{SVD}}$ & $\Delta_{31}^{\text{Haar}}$ & $\mathbb{E}[S_{31}^{(f)}]_{\text{UV}}$ & $\Delta_{\text{skew}}$ & $\Delta_{\text{RG}}$ & $\operatorname{Med}[S_{31}^{(f)}]_{M_Z}$ (PDG) \\
\midrule
Up ($u$) & $(6, 8)$ & $+4.560$ & $+0.619$ & $+0.627$ & $-0.603$ & $5.203$ & $-0.046$ & $-0.056$ & $5.10$ ($5.13$) \\
Down ($d$) & $(6, 1)$ & $+2.280$ & $+0.619$ & $+0.432$ & $-0.421$ & $2.909$ & $-0.052$ & $+0.055$ & $2.91$ ($2.98$) \\
Down ($d, M_d=2$) & $(6, 2)$ & $+2.606$ & $+0.619$ & $+0.520$ & $-0.504$ & $3.241$ & $-0.051$ & $+0.055$ & $3.24$ ($2.98$) \\
Leptons ($e$) & $(0, 9)$ & $+2.931$ & $+0.000$ & $+0.638$ & $+0.000$ & $3.569$ & $-0.052$ & $+0.000$ & $3.52$ ($3.54$) \\
\bottomrule
\end{tabular}%
}
\caption{Additive decomposition of the 1--3 generational logarithmic mass spans $S_{31}^{(f)} \equiv \log_{10}(m_{f,3}/m_{f,1})$ (in base-$10$ dex; sample means carry MC standard error $\pm 0.003\text{--}0.005\text{ dex}$) from eq.~\eqref{eq:log_mass_span_13}, showing $\mu_{31}(M_L, M_R) = \frac{3}{4\ln 10}(M_L + M_R)$, intra-block Vandermonde shifts $\Delta_{L,31}^{\text{SVD}}$ and $\Delta_{R,31}^{\text{SVD}}$ (exact $M=1$ value $+0.4312\text{ dex}$ from eq.~\eqref{eq:exact_m1_vandermonde}), inter-block Haar shift $\Delta_{31}^{\text{Haar}}$, UV mean $\mathbb{E}[S_{31}^{(f)}]_{\text{UV}}$, skewness offset $\Delta_{\text{skew}} \equiv \operatorname{Med}[S_{31}^{(f)}]_{\text{UV}} - \mathbb{E}[S_{31}^{(f)}]_{\text{UV}}$, draw-by-draw one-loop RG shift $\Delta_{\text{RG}}$, and $N = 10^5$ evolved median $\operatorname{Med}[S_{31}^{(f)}]_{M_Z}$ vs.\ PDG~\cite{PDG2024} (consistent with the independent $10^5$-draw run in table~\ref{tab:rmt_monte_carlo} within independent-sample MC error).}
\label{tab:additive_span_decomposition}
\end{table}

\begin{table}[t]
\centering
{\scriptsize
\setlength{\tabcolsep}{2.5pt}
\begin{tabular*}{\textwidth}{@{}l@{\hspace{2\tabcolsep}\extracolsep{\fill}}lcccc@{\extracolsep{0pt}}}
\toprule
Sector & Observable & PDG & Presc.\ I median & Presc.\ I 68\% CI & Presc.\ II ($y_t$ window) \\
& & & $(6,0,8,1,9)$ & $(6,0,8,1,9)$ & median $[p_{16}, p_{84}]$ \\
& & & [$(5,0,8,1,9)$] & $[p_{16}, p_{84}]$ & $(6,0,8,1,9)$ \\
\midrule
1--3 spans & Up $\log_{10}(m_t/m_u)$ & $5.13$ & $5.11$ [$4.77$] & $[4.06, 6.24]$ & $5.06$ $[4.28, 5.94]$ \\
& Down $\log_{10}(m_b/m_d)$ & $2.98$ & $2.91$ [$2.58$] & $[2.23, 3.70]$ & $2.88$ $[2.36, 3.43]$ \\
& Lepton $\log_{10}(m_\tau/m_e)$ & $3.54$ & $3.52$ [$3.52$] & $[2.72, 4.42]$ & $3.52$ $[2.72, 4.42]$ \\
\midrule
2--3 spans, & Top-charm $\log_{10}(m_t/m_c)$ & $2.44$ & $2.39$ [$2.17$] & $[1.53, 3.34]$ & $2.36$ $[1.76, 2.95]$ \\
ratios \& & Bottom-strange $\log_{10}(m_b/m_s)$ & $1.71$ & $1.74$ [$1.52$] & $[1.08, 2.51]$ & $1.71$ $[1.18, 2.24]$ \\
$\nu$ splitting & Tau-muon $\log_{10}(m_\tau/m_\mu)$ & $1.23$ & $1.25$ [$1.25$] & $[0.76, 1.80]$ & $1.25$ $[0.76, 1.80]$ \\
& $^{\dagger}$Lepton ratio $\mathcal{R}_{12/23}^{(e)}$ & $1.89$ & $1.81$ [$1.82$] & $[0.92, 3.57]$ & $1.81$ $[0.92, 3.57]$ \\
& $^{\dagger}$Up-quark ratio $\mathcal{R}_{12/23}^{(u)}$ & $1.10$ & $1.12$ [$1.18$] & $[0.60, 2.10]$ & $1.15$ $[0.65, 1.95]$ \\
& $^{\dagger}$Down-quark ratio $\mathcal{R}_{12/23}^{(d)}$ & $0.74$ & $0.64$ [$0.67$] & $[0.32, 1.30]$ & $0.67$ $[0.34, 1.28]$ \\
& $\nu$ split $\log_{10}(\Delta m_{21}^2/|\Delta m_{31}^2|)$ & $-1.53$ & $-1.22$ [$-1.22$] & $[-2.04, -0.60]$ & $-1.21$ $[-2.04, -0.61]$ \\
\midrule
CKM mixing & Cabibbo mixing $|V_{us}|$ & $0.2250$ & $0.154$ [$0.200$] & $[0.045, 0.443]$ & $0.150$ $[0.043, 0.436]$ \\
($Q_L$ bridge) & $2\text{--}3$ mixing $|V_{cb}|$ & $0.0418$ & $0.025$ [$0.041$] & $[0.004, 0.126]$ & $0.026$ $[0.007, 0.091]$ \\
& $1\text{--}3$ mixing $|V_{ub}|$ & $0.0037$ & $0.0033$ [$0.0069$] & $[0.0005, 0.017]$ & $0.0035$ $[0.0010, 0.012]$ \\
& CKM phase sine $|\sin\delta_{\text{CKM}}|$ & $0.910$ & $0.612$ [$0.622$] & $[0.186, 0.952]$ & $0.607$ $[0.185, 0.951]$ \\
& $^{\dagger}$Quark $|J_{\text{CP}}^{\text{CKM}}|$ ($10^{-5}$) & $3.08$ & $0.45$ [$1.98$] & $[0.01, 11.2]$ & $0.51$ $[0.04, 5.1]$ \\
\midrule
PMNS mixing & Solar sine $\sin\theta_{12}^{\text{PMNS}}$ & $0.554$ & $0.707$ [$0.708$] & $[0.401, 0.916]$ & $0.707$ $[0.407, 0.917]$ \\
($M_L{=}0$ Haar) & Atmospheric sine $\sin\theta_{23}^{\text{PMNS}}$ & $0.738$ & $0.707$ [$0.706$] & $[0.400, 0.916]$ & $0.702$ $[0.396, 0.915]$ \\
& Reactor sine $\sin\theta_{13}^{\text{PMNS}}$ & $0.148$ & $0.540$ [$0.540$] & $[0.289, 0.774]$ & $0.544$ $[0.290, 0.775]$ \\
& $^{\dagger}$Lepton $|J_{\text{CP}}^{\text{PMNS}}|$ & $\approx 0.023$ & $0.0255$ [$0.0254$] & $[0.0070, 0.0548]$ & $0.0254$ $[0.0070, 0.0550]$ \\
\midrule
Seesaw $\nu$ & Mass sum $\Sigma m_\nu$ ($\text{meV}$) & $< 64$ (DESI) & $65.8$ [$65.7$] & $[56.4, 81.3]$ & $68.2$ $[38.7, 129.5]$ \\
masses & $0\nu\beta\beta$ $m_{\beta\beta}^{\text{Haar}}$ ($\text{meV}$) & $< 28\text{--}122$ & $17.2$ & $[6.9, 31.4]$ & $16.0$ $[5.9, 40.8]$ \\
& $0\nu\beta\beta$ $m_{\beta\beta}^{\text{cond}}$ ($\text{meV}$) & $< 28\text{--}122$ & $4.22$ & $[1.68, 8.74]$ & $4.38$ \\
& $\beta$-decay $m_\beta^{\text{Haar}}$ ($\text{meV}$) & $< 450$ & $29.8$ & $[18.2, 40.3]$ & $27.6$ $[13.5, 61.4]$ \\
& $\beta$-decay $m_\beta^{\text{cond}}$ ($\text{meV}$) & $< 450$ & $10.7$ & $[8.04, 16.9]$ & $11.8$ \\

\bottomrule
\end{tabular*}
\par}
\caption{Evolved Standard Model flavor observables in the $\overline{\text{MS}}$ scheme at $\mu = M_Z$~\cite{PDG2024} (with neutrino oscillation parameters consistent with PDG and NuFIT-6.0~\cite{PDG2024,Esteban2024}), 4 derived invariants ($^{\dagger}$), and Type-I seesaw ($\boldsymbol{\kappa}_\nu^{\text{inv}} = \mathbf{W}_\nu \boldsymbol{\mathcal{M}}_N^{-1}\mathbf{W}_\nu^\top$) neutrino mass observables from $N = 10^5$ realizations (bootstrap standard errors on medians are $\le 0.005\text{ dex}$ for spans/ratios, $\le 0.002$ for sines, and $\le 0.05\text{ meV}$ for neutrino masses). Here columns~4--5 report \emph{Prescription I} medians at $(6, 0, 8, 1, 9)$ (with the CKM-centered neighbor $(5, 0, 8, 1, 9)$ in brackets) and $68\%$ intervals $[p_{16}, p_{84}]$; column~6 reports \emph{Prescription II} (eq.~\eqref{eq:Y_phys_affine}, including fluctuating $m_{\nu 3}^{\text{draw}}$) conditioned on $y_t^{\text{draw}}(\Lambda_{\text{UV}}) \in [0.242, 0.969]$ ($31.9\%$ $y_t$-window efficiency, $7.6\%$ joint 4-scale efficiency). For $m_{\beta\beta}$ and $m_\beta$, separate rows report unconditioned Haar results ($m_{\beta\beta, \beta}^{\text{Haar}}$) and PMNS-conditioned results ($m_{\beta\beta, \beta}^{\text{cond}}$, evaluated with PMNS mixing angles fixed to PDG central values while sampling Haar Dirac/Majorana phases at $M_L = 0$; column~6 intervals are shown for the unconditioned rows). Cosmological, $0\nu\beta\beta$, and $\beta$-decay limits reflect DESI DR2 + Planck flat $\Lambda$CDM~\cite{DESI2025}, KamLAND-Zen~\cite{KamLANDZen2024}, and KATRIN~\cite{KATRIN2025}.}
\label{tab:rmt_monte_carlo}
\end{table}

\section{Monte Carlo benchmark, integer scan, and Froggatt-Nielsen comparison}\label{sec:monte_carlo_audit}

\subsection{Systematic integer-grid scan and \texorpdfstring{$N = 10^5$}{N = 100,000} RGE-evolved results}\label{sec:mc_scan_results}

\begin{figure}[t]
\centering
\includegraphics[width=\textwidth]{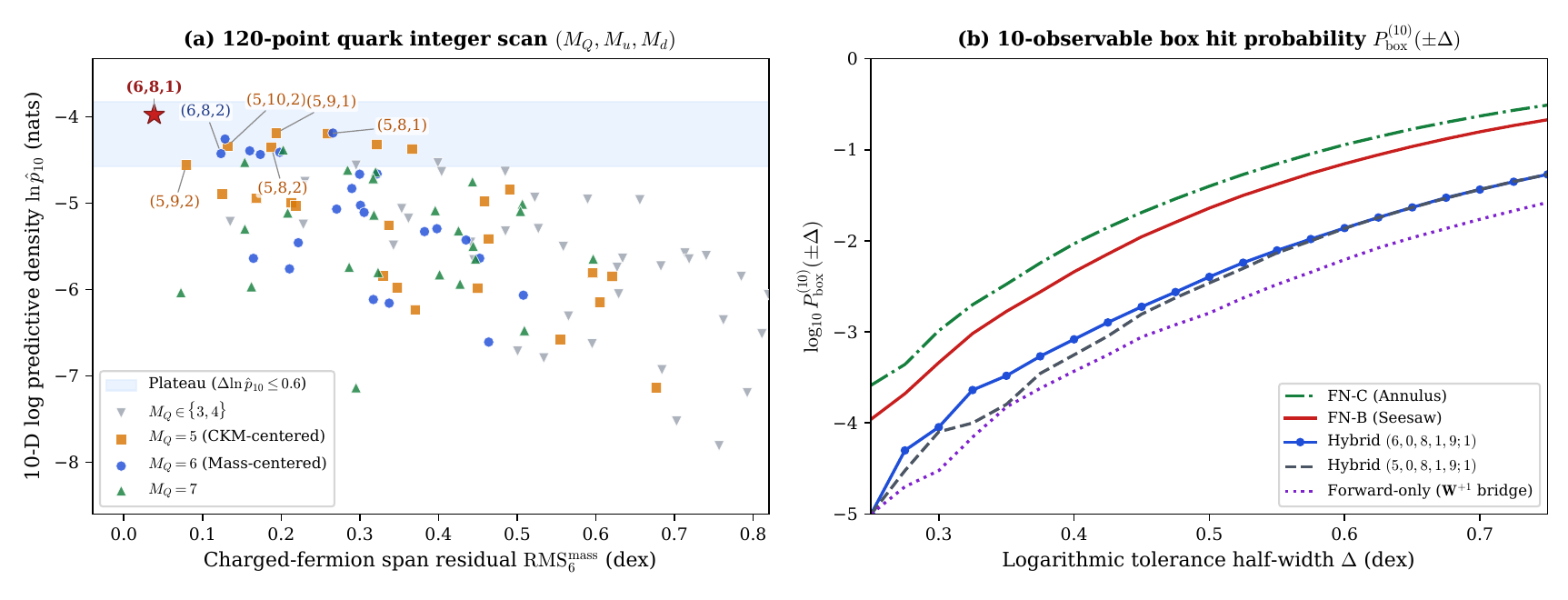}
\caption{(a) 120-point quark integer scan over $(M_Q, M_u, M_d)$ at $(M_L, M_e; M_{\nu,D}) = (0, 9; 1)$, showing 10-observable $k$-NN log predictive density $\ln\hat{p}_{10}$ versus six-span median residual $\text{RMS}_6^{\text{mass}}$ across $M_Q$ families and highlighting the $\Delta\ln\hat{p}_{10} \le 0.6\text{ nat}$ plateau linking mass-centered $(6, 8, 1)$ with CKM-centered $M_Q = 5$ neighbors. (b) Simultaneous 10-observable tolerance-box hit probability $\log_{10} P_{\text{box}}^{(10)}(\pm\Delta)$ versus $\Delta \in [0.25, 0.75]\text{ dex}$ ($N = 10^5$ draws) comparing Hybrid $(6,0,8,1,9;1)$ and $(5,0,8,1,9;1)$ against the homogeneous forward-bridge baseline and Froggatt-Nielsen benchmarks FN-B and FN-C.}
\label{fig:rg_and_fn_comparison}
\end{figure}

Table~\ref{tab:rmt_monte_carlo} reports our $N = 10^5$ Monte Carlo evaluation evolved from $\Lambda_{\text{UV}}$ to $M_Z$ via appendix~\ref{app:rg_invariance}. Because universal trace terms $T_Y(\mu)$ cancel in intra-sector ratios and mixing angles at one loop, the quark, charged-lepton, and neutrino sectors are statistically independent. We exploit this factorization to evaluate non-parametric $k$-NN Euclidean ball log predictive densities $\ln\hat{p}_{10}(\mathbf{x}_{\text{PDG}}) = \ln\hat{p}_{q,7} + \ln\hat{p}_{e,2} + \ln\hat{p}_{\nu,1}$ and $\ln\hat{p}_{14}(\mathbf{x}_{\text{PDG}}) = \ln\hat{p}_{q,8} + \ln\hat{p}_{e,2} + \ln\hat{p}_{\nu,1} + \ln p_{\text{PMNS},3}^{\text{Haar}}$, where $\hat{p}_d(\mathbf{x}) \equiv k_{\text{NN}} / [N V_d r_{(k_{\text{NN}})}^d]$ ($V_d = \pi^{d/2}/\Gamma(\frac{d}{2}+1)$) uses $k_{\text{NN}} = 60$ at $N = 10^5$ and $k_{\text{NN}} = 25$ in the $N = 2.5 \times 10^4$ coarse scan (with a joint $d_{\ell\nu} = 6$ lepton-neutrino block when $q_L \ne \mathbf{0}$ in Froggatt-Nielsen models and the closed-form $\text{U}(3)$ Haar logit density $\ln p_{\text{PMNS},3}^{\text{Haar}} = -3.61\text{ nats}$ at $M_L = 0$). Here the 10-observable set comprises $\{\log_{10}(m_{f,3}/m_{f,1}), \log_{10}(m_{f,3}/m_{f,2})\}_{f\in\{u,d,e\}}$, $\log_{10}|V_{us,cb,ub}|$, and $\log_{10}(\Delta m_{21}^2/|\Delta m_{31}^2|)$, while the 14-observable set appends the base-$10$ logit coordinates $\ell_\alpha \equiv \log_{10}[s_\alpha^2/(1 - s_\alpha^2)]$ for $s_\alpha \in \{|\sin\delta_{\text{CKM}}|, \sin\theta_{12,23,13}^{\text{PMNS}}\}$ (whose relative log-versus-logit metric weight is convention-dependent, whereas the tolerance-box curves $P_{\text{box}}^{(10)}(\pm\Delta)$ in figure~\ref{fig:rg_and_fn_comparison}(b) confirm the relative ordering without smoothing).

Scanning all $120$ quark integer triples $(M_Q, M_u, M_d) \in \{3,\dots,7\} \times \{5,\dots,10\} \times \{0,\dots,3\}$ at $(M_L, M_e; M_{\nu,D}) = (0, 9; 1)$ ($2.5 \times 10^4$ draws per grid point, re-verified at $10^5$ draws on the top $35$ candidates with quark-block standard error $\sigma_{\ln\hat{p}} \approx 1/\sqrt{60} \approx 0.13\text{ nats}$) reveals a smooth trade-off along a narrow predictive-density plateau (figure~\ref{fig:rg_and_fn_comparison}(a)):
\begin{itemize}
\item \emph{Mass-centered vs.\ CKM-centered plateau optima:} At $N = 10^5$ draws, $(6, 8, 1)$ achieves both the highest predictive density ($\ln\hat{p}_{10} = -3.98\text{ nats}$, $\ln\hat{p}_{14} = -9.42\text{ nats}$) and the sharpest six-span alignment ($\text{RMS}_6^{\text{mass}} = 0.039\text{ dex}$). It sits atop a narrow $\Delta\ln\hat{p}_{10} \le 0.6\text{ nat}$ plateau populated exclusively by $M_Q \in \{5, 6\}$ neighbors: the representative benchmarks $(5, 8, 1)$, $(5, 8, 2)$, $(6, 8, 2)$, and $(5, 9, 2)$ detailed in table~\ref{tab:fn_comparison_summary}---with $(5, 9, 2)$ achieving the second-highest 14-observable density ($\ln\hat{p}_{14} = -9.52\text{ nats}$) and $\text{RMS}_6^{\text{mass}} = 0.079\text{ dex}$---together with $(5, 9, 1)$, $(6, 10, 1)$, $(6, 9, 1)$, $(5, 7, 2)$, and $(5, 10, 2)$ ($\ln\hat{p}_{10} \in [-4.34, -4.19]\text{ nats}$, $\text{RMS}_6^{\text{mass}} \in [0.129, 0.321]\text{ dex}$).
\item \emph{Role of the downward CKM RGE shift and shared-bridge correlations:} Because $|V_{cb}|$ and $|V_{ub}|$ decrease by $-0.056\text{ dex}$ ($\times 0.880$) from $\Lambda_{\text{UV}}$ to $M_Z$ (eq.~\eqref{eq:rg_bounds_final}), $(6, 0, 8, 1, 9; 1)$ yields $\operatorname{Med}[|V_{us}|] = 0.154$, $\operatorname{Med}[|V_{cb}|] = 0.025$, $\operatorname{Med}[|V_{ub}|] = 0.0033$, and---because $J_{\text{CP}}^{\text{CKM}} \propto |V_{us}|\,|V_{cb}|\,|V_{ub}|$ compounds all three downward offsets---$\operatorname{Med}[|J_{\text{CP}}^{\text{CKM}}|] = 0.45 \times 10^{-5}$ (figure~\ref{fig:ckm_and_correlations}(a)), while achieving $\text{RMS}_6^{\text{mass}} = 0.039\text{ dex}$ and saturating the $\sim 0.02\text{--}0.05\text{ dex}$ PDG $\overline{\text{MS}}$ uncertainties on $m_u(M_Z)$ and $m_d(M_Z)$ (figure~\ref{fig:spacing_and_spectra}(b), with $\mathbb{P}(|V_{us}| > |V_{cb}| > |V_{ub}|) = 73.2\%$ and $\mathbb{P}(\mathcal{R}_{12/23}^{(d)} < 1) = 73.8\%$). Reflecting the discrete $\frac{1}{4}\text{ nat}$ ($\approx 0.11\text{ dex}$) quantization of integer step counts, stepping to $M_Q = 5$ centers the CKM and Jarlskog medians directly on experiment: $(5, 0, 8, 1, 9; 1)$ gives $\operatorname{Med}[|V_{us}|] = 0.200$ (PDG $0.2250$), $\operatorname{Med}[|V_{cb}|] = 0.041$ (PDG $0.0418$), and $\operatorname{Med}[|J_{\text{CP}}^{\text{CKM}}|] = 1.98 \times 10^{-5}$ (PDG $3.08 \times 10^{-5}$; $\mathbb{P}_{\text{Wolf}} = 70.4\%$), while $(5, 0, 9, 2, 9; 1)$ simultaneously restores the quark mass spans ($\text{RMS}_6^{\text{mass}} = 0.079\text{ dex}$) with $\operatorname{Med}[|V_{us}|] = 0.219$, $\operatorname{Med}[|V_{cb}|] = 0.045$, and $\operatorname{Med}[|J_{\text{CP}}^{\text{CKM}}|] = 2.68 \times 10^{-5}$ ($\mathbb{P}_{\text{Wolf}} = 69.8\%$). Moreover, at $(6, 0, 8, 1, 9; 1)$, the shared quark bridge $\mathbf{B}_Q$ induces strong correlations---$\rho(\log_{10}(m_t/m_u), \log_{10}(m_t/m_c)) = +0.55$, $\rho(\log_{10}(m_t/m_c), \log_{10}(m_b/m_s)) = +0.71$, $\rho(\log_{10}(m_b/m_d), \log_{10}|V_{us}|) = -0.18$, and $\rho(\log_{10}(m_t/m_c), \log_{10}|V_{cb}|) = -0.78$ (figure~\ref{fig:ckm_and_correlations}(b)); although negative correlation pulls the conditional median of $\log_{10}(m_t/m_c)$ slightly downward when $|V_{cb}|$ fluctuates upward to $0.0418$ (while pulling $\log_{10}(m_b/m_s)$ from $1.74$ closer to $1.71$), the $(+0.22, +0.05)\text{ dex}$ offset from the unconditional median is small relative to the ensemble spread, placing the PDG point well within the joint $68\%$ highest-density region.
\end{itemize}

\begin{table}[t]
\centering
{\footnotesize
\setlength{\tabcolsep}{2pt}
\begin{tabular*}{\textwidth}{@{}l@{\extracolsep{\fill}}cccccc@{\extracolsep{0pt}}}
\toprule
Benchmark ensemble & $k_{\text{intra}}$ & $\text{RMS}_6^{\text{mass}}$ & $\ln\hat{p}_{10}$ & $\ln\hat{p}_{14}$ & $\mathbb{P}_{\text{Wolf}}$ & $10^3 P_{\text{box}}^{(10)}$ \\
& $(+k_{\text{scale}})$ & (dex) & (nats) & (nats) & (\%) & $(\pm 0.50)$ \\
\midrule
Hybrid $(6,0,8,1,9;1)$ (Presc.\ I) & $6\;(+4)$ & $0.039$ & $-3.98$ & $-9.42$ & $73.2$ & $4.02$ \\
Hybrid $(6,0,8,1,9;1)$ (Presc.\ II)$^{\text{a}}$ & $6\;(+4)$ & $0.063$ & $-4.48$ & $-9.79$ & $74.0$ & $2.48$ \\
Hybrid $(5,0,9,2,9;1)$ & $6\;(+4)$ & $0.079$ & $-4.55$ & $-9.52$ & $69.8$ & $3.93$ \\
Hybrid $(5,0,8,2,9;1)$ & $6\;(+4)$ & $0.188$ & $-4.35$ & $-9.72$ & $70.3$ & $3.46$ \\
Hybrid $(5,0,8,1,9;1)$ & $6\;(+4)$ & $0.259$ & $-4.19$ & $-9.77$ & $70.4$ & $3.45$ \\
Hybrid $(6,0,8,2,9;1)$ & $6\;(+4)$ & $0.123$ & $-4.43$ & $-10.13$ & $72.9$ & $3.86$ \\
4D chain $(6,0,8,1,9;1)$ & $8\;(+4)$ & $0.414$ & $-4.71$ & $-10.10$ & $65.9$ & $4.84$ \\
Forward bridge $(6,0,8,1,9;1)$ & $6\;(+4)$ & $0.386$ & $-5.51$ & $-10.82$ & $27.0$ & $1.61$ \\
Mixed bi-random $(6,0,8,1,9;1)$ & $6\;(+4)$ & $2.722$ & $-16.25$ & $-21.72$ & $50.9$ & $<0.01$ \\
RMT-$\text{SU}(5)$ $(6,0,6,0,6;1)$~\cite{vonGersdorff2017} & $3\;(+4)$ & $0.729$ & $-8.08$ & $-13.91$ & $26.9$ & $0.23$ \\
\midrule
FN-$\text{SU}(5)$ unified$^{\text{b}}$ & $5\;(+2)$ & $0.707$ & $-11.07$ & $-14.95$ & $83.7$ & $0.06$ \\
FN-B (seesaw Ginibre)$^{\text{b}}$ & $11\!\to\!8\;(+2)$ & $0.203$ & $-1.71$ & $-5.84$ & $82.3$ & $22.9$ \\
FN-C (narrow annulus)$^{\text{b}}$ & $11\!\to\!8\;(+2)$ & $0.201$ & $-1.41$ & $-4.90$ & $87.7$ & $39.8$ \\
\bottomrule
\end{tabular*}
\vspace{3pt}
\parbox{\textwidth}{\scriptsize
$^{\text{a}}$Prior-included $y_t$-window values ($\times P_{\text{accept}}$ with $P_{\text{accept}} = 0.319$, $\ln P_{\text{accept}} = -1.14\text{ nats}$); unpenalized conditional log-densities are $\ln\hat{p}_{10} = -3.34$ and $\ln\hat{p}_{14} = -8.64$, while joint four-scale acceptance adds $-1.44\text{ nats}$ ($\ln P_{4\text{-scale}} = -2.58\text{ nats}$).\\
$^{\text{b}}$FN models dynamically predict $m_b/m_t$ and $m_\tau/m_t$ using $+2$ overall scales ($y_{u,0}, m_{\nu 3}$). Representative single-Higgs ($\epsilon_{\text{FN}} = 0.225$) benchmark charges following standard horizontal $\text{U}(1)_{\text{FN}}$ and seesaw semi-anarchy constructions~\cite{FroggattNielsen1979,LeurerNirSeiberg1993,IrgesLavignacRamond1998,AltarelliFeruglioMasina2003,AltarelliFeruglio2004}: $q(\mathbf{10})=(3,2,0),\, q(\bar{\mathbf{5}})=(4,3,2)$ for FN-$\text{SU}(5)$, and $q_Q=(3,2,0),\, q_u=(5,2,0),\, q_d=(4,3,2),\, q_L=(1,0,0),\, q_e=(7,4,2)$ for FN-B/C ($11\!\to\!8$ denotes $10$ nonzero charges plus $\epsilon_{\text{FN}}$ reducing to $8$ independent intra-sector combinations; FN-C samples $|g_{ij}| \in [1/\sqrt{3}, \sqrt{3}]$ uniformly with random phases).}
\par}
\caption{Comparison of hybrid $\text{GL}(3, \mathbb{C})$ walks, homogeneous random-product baselines, the terminal-dressed 4D messenger chain at $(\kappa_L, \kappa_R) = (0.40, 1.00)$ ($|Y_{0,u}| \approx 2.3 < \sqrt{4\pi}$), and single-step ($M=1$) Froggatt-Nielsen (FN) benchmarks ($\epsilon_{\text{FN}} = 0.225$). Step-count tuples follow $(M_Q, M_L, M_u, M_d, M_e; M_{\nu,D})$. Columns report intra-sector ($+$scale) parameter counts, six-span median residual $\text{RMS}_6^{\text{mass}}$, block-factorized log predictive densities $\ln\hat{p}_{10}$ and $\ln\hat{p}_{14}$, Wolfenstein ordering fraction $\mathbb{P}_{\text{Wolf}} \equiv \mathbb{P}(|V_{us}| > |V_{cb}| > |V_{ub}|)$, and 10-observable box hit probability $P_{\text{box}}^{(10)}(\pm 0.50\text{ dex})$ (full $\Delta$ dependence in figure~\ref{fig:rg_and_fn_comparison}(b)).}
\label{tab:fn_comparison_summary}
\end{table}

\subsection{Dispersion cost versus Froggatt-Nielsen and neutrino sector bounds}\label{sec:fn_and_neutrinos}

Table~\ref{tab:fn_comparison_summary} and figure~\ref{fig:rg_and_fn_comparison}(b) clarify both what the hybrid $\text{GL}(3, \mathbb{C})$ walk gains over homogeneous random products and the fundamental trade-off between emergent stochastic hierarchies and symmetry-engineered Froggatt-Nielsen models:
\begin{enumerate}
\item \emph{Structural trade-off against forward, mixed, and FN ensembles:} Within flavor-anarchic ($\text{U}(3)^5$-invariant) random-product ensembles, flipping the weak-doublet bridge from $\mathbf{W}^{+1}$ to $\mathbf{W}^{-1}$ at $(6,0,8,1,9;1)$ boosts the three-angle Wolfenstein ordering rate from $27.0\%$ to $73.2\%$ (versus $50.9\%$ for mixed $\mathbf{W}_1^{-1}\mathbf{W}_2$ stages, which also double the per-stage Lyapunov span to $\frac{3}{2}\text{ nats}$ at fixed $M$), raises $\mathbb{P}(\mathcal{R}_e > \mathcal{R}_u > \mathcal{R}_d)$ from $0.221$ to $0.515$, and improves the 10-observable predictive density by $\Delta\ln\hat{p}_{10} = +1.53\text{ nats}$ ($\approx 4.6\times$). Conversely, comparing against representative single-Higgs non-unified seesaw Froggatt-Nielsen benchmarks at $\epsilon_{\text{FN}} = 0.225$~\cite{FroggattNielsen1979,LeurerNirSeiberg1993,IrgesLavignacRamond1998,AltarelliFeruglioMasina2003,AltarelliFeruglio2004}---assigned horizontal charges $q_Q = (3,2,0)$, $q_u = (5,2,0)$, $q_d = (4,3,2)$, $q_L = (1,0,0)$, and $q_e = (7,4,2)$, with complex Ginibre coefficients in FN-B and uniform modulus $|g_{ij}| \in [1/\sqrt{3}, \sqrt{3}]$ with random phase in FN-C---isolates a sharp variance trade-off. Because eq.~\eqref{eq:asymptotic_log_variance} locks multi-step variance to drift ($\operatorname{Var}[\ln\sigma_k] \propto M$) in a single-channel product, a $7\text{--}14$ step walk expands the logarithmic Cartan phase-space volume relative to a single-step ($M=1$) Ginibre matrix. Although the hybrid walk's finer $\frac{1}{4}\text{ nat}$ ($\approx 0.109\text{ dex}$) step granularity achieves a $5\times$ smaller median mass residual ($\text{RMS}_6^{\text{mass}} = 0.039\text{ dex}$) than integer-charge Froggatt-Nielsen ($\text{RMS}_6^{\text{mass}} = 0.203\text{ dex}$), linear multi-step variance growth lowers its point predictive density: when $\text{U}(3)^5$ symmetry is broken explicitly by generation-dependent charges, FN-B ($8$ symmetry-reduced intra-sector parameters $+ 2$ overall scales $= 10$ total parameters, dynamically generating $m_b/m_t$ and $m_\tau/m_t$) exceeds the single-channel hybrid walk ($6$ discrete pathway lengths $+ 4$ external sector scales $= 10$ total parameters) by $\Delta\ln\hat{p}_{10} = 2.27\text{ nats}$ ($\approx 9.7\times$ in point density and $\approx 5.7\times$ in $\pm 0.50\text{ dex}$ box hit rate under Prescription~I; under Prescription~II, conditioning on the $y_t$ window narrows the shared-bridge spread to give a conditional gap of $1.63\text{ nats}$, or $2.77\text{ nats}$ after including the $\ln(0.319) = -1.14\text{ nat}$ prior acceptance factor).
\item \emph{Reactor angle, neutrino mass bounds, and low-energy falsifiability:} Under $M_L = 0$ Haar anarchy, $\sin\theta_{12}^{\text{PMNS}}$ (two-sided equal-tail $p = 0.615$), $\sin\theta_{23}^{\text{PMNS}}$ ($p = 0.911$), and $|\sin\delta_{\text{CKM}}|$ ($p = 0.444$) lie near their ensemble medians, whereas $\sin\theta_{13}^{\text{PMNS}} = 0.148$ sits at a one-sided lower cumulative probability $\mathbb{P}_{\text{Haar}}(\sin\theta_{13}^{\text{PMNS}} \le 0.148) = 2s_{13}^2 - s_{13}^4 = 4.33\%$ (two-sided equal-tail $p = 0.087$)~\cite{deGouveaMurayama2003,deGouveaMurayama2015}. At $M_L = 0$, left-unitary invariance locks $\mathbf{U}_{\text{PMNS}}$ to exact $\text{U}(3)$ Haar measure independently of the singular-value dispersion, while within any $\text{U}(3)$-equivariant $3 \times 3$ product, $\theta_{13}^{\text{PMNS}}$ cannot be suppressed dynamically via $M_L \ge 1$ without spoiling large solar or atmospheric mixing because singular-value ratios obey $\sigma_{L,1}/\sigma_{L,3} = (\sigma_{L,1}/\sigma_{L,2})(\sigma_{L,2}/\sigma_{L,3})$ (suppressing $\theta_{13}^{\text{PMNS}}$ without discrete non-Abelian flavor symmetries would violate the isotropic maximum-entropy prior); statistically, however, across four independent angular observables $(\theta_{12}^{\text{PMNS}}, \theta_{23}^{\text{PMNS}}, \theta_{13}^{\text{PMNS}}, |\sin\delta_{\text{CKM}}|)$ in a single quenched realization, the probability that at least one exhibits a tail excursion of this size is $1 - (1 - 0.0867)^4 = 30.4\%$ ($16.2\%$ in the lower tail alone).

For the normal-ordered seesaw spectrum, the unconditioned ensemble predicts $\operatorname{Med}[\Sigma m_\nu] = 65.8^{+15.5}_{-9.4}\text{ meV}$---just above the $\approx 59\text{ meV}$ normal-ordering oscillation floor---which lies slightly above the stringent DESI DR2 + Planck flat-$\Lambda$CDM $95\%$ CL upper bound $\Sigma m_\nu < 64\text{ meV}$~\cite{DESI2025} (creating mild tension in flat $\Lambda$CDM, though conditioning on the empirical solar splitting $\Delta m_{21}^2$ within $\pm 0.05\text{ dex}$ pulls the median below the bound to $\Sigma m_\nu^{\text{osc}} = 60.5^{+3.9}_{-1.4}\text{ meV}$, and dynamical dark-energy $w_0w_a$CDM extensions relax the cosmological limit to $< 120\text{--}160\text{ meV}$). Both the unconditioned Haar median $\operatorname{Med}[m_{\beta\beta}^{\text{Haar}}] = 17.2^{+14.2}_{-10.3}\text{ meV}$ and the PMNS-angle-conditioned median $\operatorname{Med}[m_{\beta\beta}^{\text{cond}}] = 4.22^{+4.51}_{-2.55}\text{ meV}$ (or $3.10^{+1.54}_{-1.31}\text{ meV}$ when also conditioned on $\Delta m_{21}^2$) lie well below the complete KamLAND-Zen $90\%$ CL limit $m_{\beta\beta} < 28\text{--}122\text{ meV}$~\cite{KamLANDZen2024}. Finally, although high-scale messenger decoupling ($m_{L,R} \gtrsim 10^{17}\text{ GeV}$ or the zero-derivative auxiliary limit) eliminates TeV-scale FCNCs---leaving the infrared EFT below $\Lambda_{\text{UV}}$ degenerate in flavor-changing processes with non-unified seesaw Froggatt-Nielsen models---the mechanism remains falsifiable via low-energy neutrino and nucleon-decay tests, requiring strict normal neutrino mass ordering, $m_{\beta\beta}$ at the few-meV level, and the absence of minimal $\text{SU}(5)$ or $\text{SO}(10)$ gauge-mediated proton decay.
\end{enumerate}

\section{Conclusions}\label{sec:conclusions}

We have shown that the systematic preference of homogeneous forward Ginibre products for $\mathcal{R}_{12/23} > 1$ and inverted median CKM mixing ($|V_{us}| < |V_{cb}|$) stems from the $2:1$ Euler digamma drift ratio $[\psi(2)-\psi(1)]/[\psi(3)-\psi(2)] = 2$, whereas mixed bi-random steps $\mathbf{W}_1^{-1}\mathbf{W}_2$ lock the asymptotic drift ratio to $1:1$. Extending the $\text{U}(3)^5$-invariant random walk on $\text{GL}(3, \mathbb{C})$ by pairing left-handed inverse-Ginibre bridges on weak doublets with right-handed forward-Ginibre cascades on weak singlets flips the doublet drift to $1:2$, realizing Wolfenstein CKM ordering in $> 70\%$ of realizations alongside the rational asymptotic spacing law $\mathcal{R}_{12/23}^{\text{asym}}(M_L, M_R) = (M_L + 2M_R)/(2M_L + M_R) \in [0.5, 2.0]$. Across $10^5$ one-loop RGE-evolved draws with six discrete pathway lengths, four external overall sector scales, and zero horizontal generational charges, $(6, 0, 8, 1, 9; 1)$ matches all six charged-fermion mass spans to $\text{RMS}_6^{\text{mass}} = 0.039\text{ dex}$ on a narrow predictive-density plateau shared with CKM-centered $M_Q = 5$ neighbors. Contrasting a 4D vector-like messenger benchmark against a zero-derivative chiral Grassmann auxiliary limit further demonstrates that wavefunction dilution ($\mathbf{Z}_{L,R} \neq \mathbf{1}_3$) and positive gauge beta-function shifts ($\Delta b_i > 0$) arise specifically from propagating 4D intermediate modes rather than from the directed $\text{GL}(3, \mathbb{C})$ product itself. Whether non-propagating ultraviolet dynamics can naturally enforce this auxiliary limit while preserving isotropic maximum-entropy Ginibre weights is a natural question for future study.

\appendix

\section{Draw-by-draw one-loop RG evolution from \texorpdfstring{$\Lambda_{\text{UV}}$}{Lambda\_UV} to \texorpdfstring{$M_Z$}{M\_Z}}\label{app:rg_invariance}

To connect the UV boundary ensemble at $\Lambda_{\text{UV}} = 1.08 \times 10^{15}\text{ GeV}$ with $\overline{\text{MS}}$ observables at $\mu = M_Z = 91.1876\text{ GeV}$ ($\Delta\ln\mu \approx 30.10$; matching the charged-fermion Yukawas instead near $m_{L,R} \sim 10^{17}\text{ GeV}\text{--}M_{\text{Planck}}$ shifts intra-sector ratios by $\le 0.0065\text{ dex}$), each realization of $\mathbf{Y}_f(\mu)$ ($f \in \{u, d, e\}$) and $\boldsymbol{\kappa}_\nu(\mu)$ is evolved under the one-loop Machacek-Vaughn~\cite{MachacekVaughn1984} and Antusch et al.~\cite{Antusch2003} RGEs:
\begin{align}
16\pi^2 \frac{\dd \mathbf{Y}_f}{\dd \ln \mu} &= \left[ \left(T_Y(\mu) - G_f(\mu)\right) \mathbf{1}_3 + \mathbf{S}_f(\mu) \right] \mathbf{Y}_f(\mu), \label{eq:one_loop_rge} \\
16\pi^2 \frac{\dd \boldsymbol{\kappa}_\nu}{\dd \ln \mu} &= \left(-3 g_2^2(\mu) + 2\lambda(\mu) + 2 T_Y(\mu)\right) \boldsymbol{\kappa}_\nu(\mu) - \frac{3}{2}\!\left(\mathbf{Y}_e\mathbf{Y}_e^\dagger\boldsymbol{\kappa}_\nu + \boldsymbol{\kappa}_\nu\left(\mathbf{Y}_e\mathbf{Y}_e^\dagger\right)^{\!\top}\right), \label{eq:weinberg_rge}
\end{align}
where $T_Y = \Tr(3\mathbf{Y}_u\mathbf{Y}_u^\dagger + 3\mathbf{Y}_d\mathbf{Y}_d^\dagger + \mathbf{Y}_e\mathbf{Y}_e^\dagger)$, $G_u = \frac{17}{20}g_1^2 + \frac{9}{4}g_2^2 + 8g_3^2$ (with GUT-normalized $g_1 \equiv \sqrt{5/3}\,g'$), $G_d = \frac{1}{4}g_1^2 + \frac{9}{4}g_2^2 + 8g_3^2$, $G_e = \frac{9}{4}g_1^2 + \frac{9}{4}g_2^2$, $\mathbf{S}_{u,d} = \pm\frac{3}{2}(\mathbf{Y}_u\mathbf{Y}_u^\dagger - \mathbf{Y}_d\mathbf{Y}_d^\dagger)$, $\mathbf{S}_e = \frac{3}{2}\mathbf{Y}_e\mathbf{Y}_e^\dagger$, and $V(H) \supset \frac{1}{2}\lambda(H^\dagger H)^2$ defines the Higgs quartic coupling ($\lambda(M_Z) = m_H^2/v^2 \approx 0.258$). While $\lambda(\mu)$ turns negative around $\mu \sim 10^{10}\text{ GeV}$ in the pure SM (reflecting electroweak vacuum metastability), all flavor-universal terms $T_Y - G_f$ and $(-3g_2^2 + 2\lambda + 2T_Y)$ cancel \emph{identically} in every intra-sector mass ratio and mixing angle~\cite{MachacekVaughn1984,Antusch2003}.

Integrating $16\pi^2\frac{\dd y_t}{\dd\ln\mu} = y_t[\frac{9}{2}y_t^2 - G_u(\mu)]$ from $\Lambda_{\text{UV}}$ to $M_Z$ gives the analytical one-loop Bernoulli relation and Hill infrared quasi-fixed point~\cite{Hill1981}:
\begin{equation}
\left[y_t^{\text{draw}}(M_Z)\right]^2 = \frac{E_u(\Lambda_{\text{UV}})\left[y_t^{\text{draw}}(\Lambda_{\text{UV}})\right]^2}{1 + \frac{9 I_E}{16\pi^2}\left[y_t^{\text{draw}}(\Lambda_{\text{UV}})\right]^2}, \qquad
y_t^{\text{FP}}(M_Z) \equiv \sqrt{\frac{16\pi^2 E_u(\Lambda_{\text{UV}})}{9 I_E}} \approx 1.3563,
\label{eq:exact_bernoulli_integral}
\end{equation}
where $E_u(\mu, \Lambda_{\text{UV}}) \equiv \exp[\frac{1}{8\pi^2}\int_{\ln\mu}^{\ln\Lambda_{\text{UV}}} G_u(\mu')\,\dd\ln\mu']$ gives $E_u(\Lambda_{\text{UV}}) \equiv E_u(M_Z, \Lambda_{\text{UV}}) = 9.048$ and $I_E \equiv \int_{\ln M_Z}^{\ln\Lambda_{\text{UV}}} E_u(\mu, \Lambda_{\text{UV}})\,\dd\ln\mu$ gives $\frac{9 I_E}{16\pi^2} = 4.919$, so $y_t(\Lambda_{\text{UV}}) = 0.48452$ reproduces $y_t(M_Z) = 0.9929$. In the $\mathbf{Y}_u = \diag(y_u, y_c, y_t)$ basis, $-\frac{3}{2}\mathbf{Y}_u\mathbf{Y}_u^\dagger\mathbf{Y}_d$ enhances the third row of $\mathbf{Y}_d$ by $\xi^{-1} \equiv (1 + \frac{9 I_E}{16\pi^2}[y_t^{\text{draw}}(\Lambda_{\text{UV}})]^2)^{+1/6} > 1$ upon running down from $\Lambda_{\text{UV}}$ to $M_Z$, which increases $m_b/m_{d,s}$ while \emph{decreasing} $|V_{cb}| \simeq |(\mathbf{Y}_d)_{23}/(\mathbf{Y}_d)_{33}|$ and $|V_{ub}|$:
\begin{align}
\begin{split}
\Delta_{\text{RG}} \log_{10}\!\left(\frac{m_t}{m_{u,c}}\right) &\simeq \Delta_{\text{RG}}\log_{10}|V_{cb}| \simeq \Delta_{\text{RG}}\log_{10}|V_{ub}| \\
&\simeq -\frac{1}{6\ln 10}\ln\!\left(1 + \frac{9 I_E}{16\pi^2}\left[y_t^{\text{draw}}(\Lambda_{\text{UV}})\right]^2\right),
\end{split} \label{eq:rg_bounds_final} \\
\Delta_{\text{RG}} \log_{10}\!\left(\frac{m_b}{m_{d,s}}\right) &\simeq +\frac{1}{6\ln 10}\ln\!\left(1 + \frac{9 I_E}{16\pi^2}\left[y_t^{\text{draw}}(\Lambda_{\text{UV}})\right]^2\right). \label{eq:ckm_rg_shift}
\end{align}
At $y_t(\Lambda_{\text{UV}}) = 0.48452$, eqs.~\eqref{eq:rg_bounds_final}--\eqref{eq:ckm_rg_shift} give $\Delta_{\text{RG}}\log_{10}(m_t/m_{u,c}) = \Delta_{\text{RG}}\log_{10}|V_{cb,ub}| = -0.0556\text{ dex}$ ($\times 0.880$) and $\Delta_{\text{RG}}\log_{10}(m_b/m_{d,s}) = +0.0556\text{ dex}$ ($\times 1.137$). Finally, Weinberg-operator running ($\eta_\kappa \approx 0.665$) rescales $(M_{\text{Maj}}/c_\nu^2)_{\text{tree}}^{\text{inv}} \approx 1.61 \times 10^{15}\text{ GeV}$ to $(M_{\text{Maj}}/c_\nu^2)_{\text{1-loop}}^{\text{inv}} \approx 1.07 \times 10^{15}\text{ GeV}$.

\acknowledgments

In accordance with JHEP editorial policy on AI-assisted technologies, the authors declare that large language model tools (Google Gemini 4 Carbon) were used throughout manuscript preparation to assist with analytical derivations, prose editing, and script generation. All numerical cross checks were conducted independently and all AI-assisted content was audited by the authors, who retain full responsibility for the final publication.

\paragraph{Data and code availability.} The vectorized Python simulation script used to generate the $N = 10^5$ Monte Carlo ensembles, the 120-point integer-grid scan, and the publication figures is available from the authors upon request.

\end{document}